\documentclass[11pt,a4paper]{scrartcl}

\usepackage[T1]{fontenc}
\usepackage{libertinus}
\usepackage{amsmath,amssymb,amsthm}
\usepackage{mathtools}
\usepackage{bm}
\usepackage{bbm}
\usepackage{tabularx}
\usepackage{placeins}
\usepackage{geometry}
\usepackage{hyperref}
\usepackage{orcidlink}
\usepackage{microtype}
\usepackage{booktabs}
\usepackage{dsfont}
\usepackage{algorithm}
\usepackage{xcolor}
\hypersetup{hidelinks}
\mathtoolsset{showonlyrefs}
\usepackage[authoryear,round]{natbib}

\newtheorem{proposition}{Proposition}
\newtheorem{corollary}{Corollary}
\newtheorem{remark}{Remark}

\newcommand{\E}{\mathbb{E}}
\newcommand{\Var}{\operatorname{Var}}
\newcommand{\Cov}{\operatorname{Cov}}
\newcommand{\Nor}{\mathcal{N}}
\newcommand{\Ga}{\gamma }

\newcommand{\R}{\mathbb{R}}
\newcommand{\rt}{\mathrm{T}}
\newcommand{\new}{\mathrm{new}}

\newcommand{\augu}{\color{black}} 
\newcommand{\ech}{\color{black}}

\renewcommand{\theequation}{S.\arabic{equation}}

\title{Expectation Propagation for Multivariate Student-$t$ Probabilities via Dual Hierarchical Probit Representation}
\author{%
\begin{minipage}{0.95\textwidth}
\centering
Augusto Fasano\orcidlink{0000-0002-9734-0583}\textsuperscript{1,*},
Francesco Denti\orcidlink{0000-0003-2978-4702}\textsuperscript{2},
Francesco Pozza\orcidlink{0000-0001-8109-6849}\textsuperscript{3}
\\[0.6em]
\small
\textsuperscript{1}Department of Economics, Social Studies, Applied
Mathematics and Statistics, University of Torino and Collegio Carlo
Alberto, Italy\\
\textsuperscript{2}Department of Statistical Sciences, University of
Padova, Italy\\
\textsuperscript{3}School of Mathematics and Statistics, University
College Dublin, Ireland\\
\textsuperscript{*}Corresponding author:
\href{mailto:augusto.fasano@unito.it}{augusto.fasano@unito.it}
\end{minipage}%
}
\date{}

\begin{document}
\maketitle

\begin{abstract}
The evaluation of lower-orthant probabilities of multivariate Student-$t$ distributions represents an important computational problem in modern statistical applications. In this work, we introduce a new class of approximations for this task. Our contribution is twofold. First, we show that, by exploiting the Gaussian-Gamma scale-mixture representation of the Student-$t$ distribution, lower-orthant probabilities can be expressed as the marginal likelihood of a hierarchical Bayesian probit model. Second, we develop two expectation propagation (EP) algorithms, Gaussian-Gamma EP and structured Gaussian EP, to approximate this marginal likelihood. The two algorithms differ in their approximating families.
Gaussian-Gamma EP preserves the Gaussian-Gamma factorization
induced by the scale-mixture representation, at the cost of
ignoring posterior dependence between the Gaussian component
and the scale.
Structured Gaussian EP can represent this dependence, but
uses a Gaussian approximation for the square root of the
Gamma mixing variable. Both algorithms can be implemented efficiently by exploiting several results from the literature on skewed and heavy-tailed distributions. The competitive performance of the proposed methods, relative to state-of-the-art solutions available in the literature, is assessed through simulation studies.
\end{abstract}

\setcounter{equation}{0}
\renewcommand{\theequation}{\arabic{equation}}

\section{Introduction}
\label{sec:introduction}
The development of numerical techniques for evaluating multivariate Student-$t$ probabilities represents an active area of research, with several methodologies proposed over the last decades \citep{genz1999numerical,genz2002comparison,botev2015efficient,Cao2021,Cao2022}.
Existing approaches usually exploit structural properties of the multivariate Student-$t$ distribution to derive suitable reparametrizations of the original probability integral, thereby simplifying the computational task. These include standardization via the location-scale structure of the multivariate Student-$t$ distribution, transformations of the integration region to the unit hypercube \citep{genz1999numerical}, and the representation of the multivariate Student-$t$ distribution as a scale mixture of multivariate Gaussian distributions
\citep[see, e.g.,][]{genz2004numerical,botev2015efficient}. The transformed integrals are then typically estimated using simulation-based methods such as acceptance-rejection sampling \citep{genz1999numerical}, exponential tilting \citep{botev2015efficient}, and quasi-Monte Carlo methods \citep{Cao2021}.
From a practical point of view, many of these solutions tend to perform well in terms of accuracy.
However, the need to control Monte Carlo variability can pose computational challenges, like, e.g., long running times and/or degenerate estimates.
This is especially true in high-dimensional problems when low-rank representations of the dependence structure of the multivariate Student-$t$ distribution cannot be imposed \citep{Cao2021,Cao2022}. 

Motivated by these limitations, we take a different perspective based on a dual Bayesian model representation of multivariate Student-$t$ probabilities.
Our contribution builds on the recent work of \citet{fasano2025multivariate}, which shows that lower-orthant probabilities of multivariate Gaussian distributions can be expressed as the marginal likelihood of a suitably constructed Bayesian probit model with a Gaussian prior on the model coefficients.
We combine this identity with the well-known Gaussian-Gamma scale-mixture representation of the Student-$t$ distribution.
The resulting construction expresses the target Student-$t$ probability as the marginal likelihood of a hierarchical Bayesian probit model with a Gaussian prior on the coefficient vector, an independent Gamma scale variable, and probit likelihood factors depending on both components.

Crucially, this reformulation changes the computational task from direct integration of the multivariate Student-$t$ density over a rectangular region to the \augu computation of a marginal likelihood.
As a consequence, this marginal likelihood can be \ech approximated directly with deterministic techniques developed in Bayesian inference, such as the Laplace approximation \citep{tierney1986accurate}, variational Bayes \citep{blei2017variational} and expectation propagation (EP) \citep{minka2001expectation}.
Given its strong empirical performance \citep{minka2001expectation,cunningham2011gaussian,vehtari2020expectation,Anceschi2023,anceschi2024scalable,fasano2025multivariate,zhou2026bayesian},  in this work we focus on EP to approximate the dual marginal likelihood.
This choice is also natural in the present setting, because the dual likelihood factorizes into one-dimensional probit terms.
\augu
The additional random scale makes the dual model hierarchical, so the Gaussian-prior probit EP implementation used by \citet{fasano2025multivariate} cannot be applied unchanged.
We therefore work with a reparametrization in which the Gaussian coefficient vector and the Gamma scale variable have independent priors, while both enter the likelihood. This formulation provides the basis for two EP approaches, which handle the common random scale through different approximating families.\ech\ 
The first, which we refer to as Gaussian-Gamma EP, preserves the scale-mixture structure of the Student-$t$ distribution.
This yields an approximation in which $\beta$ and $\lambda$ are independent, and in which the likelihood-site updates have normalizing constants that can be expressed in terms of univariate noncentral-$t$ distribution functions. The second, hereafter named structured Gaussian EP, reparametrizes the scale as \smash{$w=\sqrt{\lambda}$} and approximates the joint vector $(\beta,w)$ by a full Gaussian distribution. This approximation no longer enforces the positive support of $w$, but it better captures posterior dependence between the parameters and the scale variable, leading to accurate and robust results.
\augu Both approaches reduce the required hybrid moment calculations to scalar quantities while retaining efficient rank-one updates of the Gaussian approximation.\ech

The remainder of the paper is organized as follows. Section~\ref{sec:student_t_dual} introduces the notation and derives the dual hierarchical Bayesian probit representation of multivariate Student-$t$ probabilities. Section~\ref{sec:ep_overview} summarizes the EP strategy. Sections~\ref{sec:ep} and~\ref{sec:structured_ep} develop Gaussian-Gamma EP and structured Gaussian EP, respectively. Section~\ref{sec:numerical_experiments} provides numerical experiments exploring different settings in terms of correlation matrices. Finally, Section~\ref{sec:discussion} discusses the relative benefits and practical trade-offs of the proposed approximations.


\section{Multivariate \texorpdfstring{Student-$t$}{Student-t} probabilities and the dual hierarchical probit representation}
\label{sec:student_t_dual}

Let $T$ follow an $m$-dimensional multivariate Student-$t$ distribution with location $\mu\in\R^m$, positive-definite scale matrix $\Sigma\in\R^{m\times m}$, and degrees of freedom $\nu>0$, denoted by $T\sim t_\nu(\mu,\Sigma)$.
For a threshold $u\in\R^m$, write $\mathcal R(u)=(-\infty,u_1]\times\cdots\times(-\infty,u_m]$.
The lower-orthant probability is
\begin{equation}
\label{eq:def:pr}
\begin{aligned}
    \rt_m(u;\mu,\Sigma,\nu)
    &= \Pr(T\le u) 
    = \int_{\mathcal R(u)}
    \frac{\Gamma\{(\nu+m)/2\}}
    {\Gamma(\nu/2)(\nu\pi)^{m/2}|\Sigma|^{1/2}}
    \left[1+
    \frac{1}{\nu}(t-\mu)^\top\Sigma^{-1}(t-\mu)
    \right]^{-(\nu+m)/2}dt,
\end{aligned}
\end{equation}
where inequalities are component-wise.
The location parameter can be removed without loss of generality. In fact, if
\smash{$T\sim t_\nu(\mu,\Sigma)$}, then \smash{$T\overset{d}{=}\mu+T_0$} with
\smash{$T_0\sim t_\nu(0,\Sigma)$}, and therefore
$\Pr(T\le u)=\Pr(T_0\le u-\mu)$.
In what follows, we set $\mu=0$ and omit the location parameter from the notation, writing $\rt_m(u;\Sigma,\nu)$.
Except in special cases, the integral in~\eqref{eq:def:pr} has no closed-form expression.
Direct quadrature is limited to small dimensions, while naive Monte Carlo can be inefficient for small tail probabilities.
The construction below starts from the standard Gaussian-Gamma scale-mixture representation of the multivariate Student-$t$ distribution and combines it with the dual probit representation of Gaussian probabilities.
We start by recalling the following standard scale-mixture representation of the Student-$t$ distribution, which will be used throughout; see, for example, \citet[][Eq. 1.3]{Genz2009}. 
\begin{proposition}[Scale-mixture representation of Student-$t$ distributions]
\label{prop:t:mix}
Let $\nu>0$ and let $\lambda \sim \mathrm{Ga}(\nu/2,\nu/2)$, where $\mathrm{Ga}(a,b)$ denotes a Gamma distribution with shape $a$ and rate $b$.
If, conditionally on $\lambda$,
\begin{equation*}
T\mid\lambda\sim\Nor_m(0,\Sigma/\lambda),
\end{equation*}
then $T\sim t_\nu(0,\Sigma)$.
\end{proposition}

Proposition~\ref{prop:t:mix} gives
\begin{equation}
  \label{eq:tmvt_as_expectation}
  \rt_m(u;\Sigma,\nu)
  =
  \E_\lambda\!\left[\Phi_m\!\left(u;\Sigma/\lambda\right)\right]
  =
  \E_\lambda\!\left[\Phi_m\!\left(u\sqrt{\lambda};\Sigma\right)\right], \qquad \lambda \sim \mathrm{Ga}(\nu/2,\nu/2),
\end{equation}
where $\Phi_m(\cdot;\Sigma)$ denotes the  
cumulative distribution function (cdf) of a zero-mean $m$-variate Gaussian with covariance matrix $\Sigma$.
Throughout, $\Phi(\cdot)$ denotes the standard Gaussian cdf.
Thus, the Student-$t$ probability can be written as an expectation, with respect to a scalar Gamma variable, of Gaussian lower-orthant probabilities.
For $\tilde u\in\R^m$, \citet{fasano2025multivariate} showed that $\Phi_m(\tilde u;\Sigma)$ can be represented as the marginal likelihood of a Bayesian probit model 
\begin{equation}
\label{eq:GaussianDualModel}
y_i\mid\tilde\beta
     \overset{ind}{\sim}\operatorname{Bernoulli}\!\left(\Phi(x_i^\top\tilde\beta)\right),
     \quad i=1,\ldots,m,\qquad
     \tilde\beta \sim \Nor_m\!\left(b(\tilde u),\Omega\right),
\end{equation}
where $y_i=1$, $i=1,\ldots,m$, and the triplet $(X,\Omega,b(\tilde u))$ is obtained from $(\Sigma,\tilde u)$ as follows, having defined $X=[x_1,\ldots,x_m]^\top$.
Calling $\lambda_{\min}(\Sigma)$ the smallest eigenvalue of $\Sigma$, \augu choose $\varepsilon_{\mathrm{frac}}\in(0,1)$ and set
$\varepsilon^*=\varepsilon_{\mathrm{frac}}\,\lambda_{\min}(\Sigma)$.\ech\
Take a factorization $\widetilde\Sigma=P\tilde\Lambda P^\top$ of
$\widetilde\Sigma=\Sigma-\varepsilon^*I_m$, where $P$ is invertible
and $\tilde\Lambda$ is \augu diagonal\ech\ and positive definite.
Then
\begin{equation}
    \label{eq:GaussianDualParameters}
    X=P, \qquad
    \Omega=\frac{1}{\varepsilon^*}\tilde\Lambda, \qquad
    b(\tilde u)=\frac{1}{\sqrt{\varepsilon^*}}P^{-1}\tilde u .
\end{equation}
\augu 
The result above follows because, for the Bayesian probit model~\eqref{eq:GaussianDualModel} with observations $y_i=1$, $i=1,\ldots,m$, the marginal likelihood is $\Phi_m(Xb(\tilde u);\,I_m+X\Omega X^\top)$ \citep{durante2019conjugate}.
The subtraction defining $\widetilde\Sigma$ allows rewriting $\Sigma=\varepsilon^*I_m+\widetilde\Sigma$, so that  $\Sigma/\varepsilon^*=I_m+\widetilde\Sigma/\varepsilon^*$, which has the required form $I_m+X\Omega X^\top$ under the choices in \eqref{eq:GaussianDualParameters}.
Together with $Xb(\tilde u)=\tilde u/\sqrt{\varepsilon^*}$, this gives the key identity between the marginal likelihood of model~\eqref{eq:GaussianDualModel} and the Gaussian cdf  $\Phi_m\!\left(Xb(\tilde u);\,I_m+X\Omega X^\top\right) = \Phi_m\!\left(\tilde u/\sqrt{\varepsilon^*}; \Sigma/\varepsilon^* \right) = \Phi_m(\tilde u;\Sigma)$, where the last equality follows by Gaussian rescaling.
\ech\ 

Substituting this representation into \eqref{eq:tmvt_as_expectation} with $\tilde u= u \sqrt{\lambda}$ yields an exact hierarchical probit representation for the Student-$t$ probability.
Since $b(u\sqrt{\lambda})=\sqrt{\lambda}\,b(u)$, we obtain
\begin{equation}
    \label{eq:joint_model_beta}
  \rt_m(u;\Sigma,\nu)
  = \iint
      \prod_{i=1}^m \Phi\!\left(x_i^\top\tilde\beta\right)
      \phi_m\!\left(\tilde\beta;\sqrt{\lambda}\,b(u),\Omega\right)
      \Ga\!\left(\lambda;\frac{\nu}{2},\frac{\nu}{2}\right)
    \,d\tilde\beta\,d\lambda,
\end{equation}
where $\Ga\!\left(\, \cdot \,; \nu/2,\nu/2\right)$ denotes the density of a Gamma with shape and rate parameters equal to $\nu/2$.
Here and throughout, $\phi_m(\cdot;\xi,C) $ denotes the density of an $m$-variate Gaussian with mean vector $\xi$ and covariance matrix~$C$.
For $m=1$, we write $\phi(\cdot;\xi,C)$, while $\phi(\cdot)$ denotes the standard Gaussian density.
The conditional prior in \eqref{eq:joint_model_beta} couples $\tilde\beta$ and $\lambda$.
\augu
For the EP constructions developed below, we remove this prior dependence by setting $\beta=\tilde\beta-\sqrt{\lambda}\,b(u)$. This reparametrization transfers the scale dependence to the likelihood factors while preserving the exact marginal likelihood.\ech\
Then $\beta\sim\mathcal N_m(0,\Omega)$ independently of $\lambda$, and
\begin{equation}
  \rt_m(u;\Sigma,\nu)
  = \iint
    \prod_{i=1}^m \Phi\!\left(x_i^\top \beta + \kappa_i\sqrt{\lambda}\right)
    \phi_m(\beta;0,\Omega)
    \,\Ga\!\left(\lambda;\frac{\nu}{2},\frac{\nu}{2}\right)
    \,d\beta\,d\lambda,
  \label{eq:joint_model_beta_reparam}
\end{equation}
where $\kappa_i=x_i^\top b(u)=u_i/\sqrt{\varepsilon^*}$, $i=1,\ldots,m$, having exploited that $Xb(u)=u/\sqrt{\varepsilon^*}$.
Equivalently, \eqref{eq:joint_model_beta_reparam} is the marginal likelihood of a
hierarchical probit model with independent priors
\begin{equation*}
  p(\beta,\lambda)=\phi_m(\beta;0,\Omega)\,
  \Ga\!\left(\lambda;\frac{\nu}{2},\frac{\nu}{2}\right),
\end{equation*}
and likelihood factors
\begin{equation}
\label{eq:f_i_likelihood}
f_i(\beta,\lambda)=\Phi\!\left(x_i^\top\beta+\kappa_i\sqrt{\lambda}\right),
  \qquad i=1,\ldots,m .
\end{equation}
This leads to the following key proposition.

\begin{proposition}[Dual hierarchical probit representation of the Student-$t$ probability]
\label{prop:Duality}
Let $\Sigma$ be positive definite, \augu choose
$\varepsilon_{\mathrm{frac}}\in(0,1)$, set $\varepsilon^*=\varepsilon_{\mathrm{frac}}\,\lambda_{\min}(\Sigma)$\ech, and define $\widetilde\Sigma=\Sigma-\varepsilon^*I_m$.
Let $\widetilde\Sigma=P\tilde\Lambda P^\top$, where $P$ is invertible and $\tilde\Lambda$ is {\augu diagonal} and positive definite.  Then, for every $u\in\R^m$, $\rt_m(u;\Sigma,\nu)$ equals the marginal likelihood of the model
\begin{equation}
         \beta \sim \Nor_m(0,\Omega), \qquad
         \lambda \sim \mathrm{Ga} \!\left(\frac{\nu}{2},\frac{\nu}{2}\right),
         \label{eq:DualStudentPrior}
\end{equation}
\begin{equation}
        y_i \mid \beta,\lambda
        \overset{ind}{\sim} \operatorname{Bernoulli}\!\left(\Phi(x_i^\top \beta + \kappa_i\sqrt{\lambda})\right),
        \quad i=1,\ldots,m,
        \label{eq:DualStudentLikelihood}
\end{equation}
where $y_i=1$, $i=1,\ldots,m$, and
\begin{equation}
        X=P, \qquad
        \Omega=\frac{1}{\varepsilon^*}\tilde\Lambda, \qquad
        \kappa_i=\frac{u_i}{\sqrt{\varepsilon^*}},\quad i=1,\ldots,m .
\end{equation}
\end{proposition}

\augu
Proposition \ref{prop:Duality} combines the Gaussian-probit duality of \citet{fasano2025multivariate} with the standard Gaussian–Gamma scale-mixture representation to express the Student-$t$ probability as the marginal likelihood of a hierarchical probit model with independent prior components.
This exact identity provides the basis for the computational developments below.
\augu For convenience, the dimensions and roles of the matrices defining the dual representation are summarized in Table~\ref{tab:dual_matrices}.
\ech

\begin{remark}[Choice of factorization]
\label{remark:fact:choice}
The decomposition of $\widetilde\Sigma$ is not unique.  The theory only requires $P$ to be invertible and $\tilde\Lambda$ to be \augu diagonal\ech\ and positive definite.
In the algorithms below we use the Cholesky factorization $\widetilde\Sigma=PP^\top$, with $P$ lower triangular; this corresponds to $\tilde\Lambda=I_m$ and hence $\Omega=\varepsilon^{*-1}I_m$. 
\augu This is a standard computational choice for a positive-definite matrix and yields a spherical Gaussian prior.
Our choice is also motivated by the comparison in \citet{fasano2025multivariate}, where Cholesky and eigendecompositions gave comparable accuracy and running times for Gaussian probability calculations.\ech
\end{remark}

\augu
\begin{table}[tbp]
\centering
\caption{Dimensions and roles of the matrices defining the dual
probit representation.}
\label{tab:dual_matrices}
\renewcommand{\arraystretch}{1.2}
\begin{tabular}{@{}llp{0.64\linewidth}@{}}
\toprule
Symbol & Dimension & Definition and role \\
\midrule
$\Sigma$
& $m\times m$
& Positive-definite scale matrix of the multivariate
Student-$t$ distribution. \\

$\widetilde\Sigma$
& $m\times m$
& Positive-definite residual matrix
$\widetilde\Sigma=\Sigma-\varepsilon^*I_m$. \\

$P=X$
& $m\times m$
& Invertible factorization matrix, used as the design matrix
of the dual probit model, with rows $x_i^\top$. \\

$\tilde\Lambda$
& $m\times m$
& Diagonal positive-definite matrix satisfying
$\widetilde\Sigma=P\tilde\Lambda P^\top$. \\

$\Omega$
& $m\times m$
& Covariance matrix of the Gaussian prior on $\beta$,
given by $\Omega=\tilde\Lambda/\varepsilon^*$. \\
\bottomrule
\end{tabular}
\end{table}
\ech

\section{Expectation propagation for the dual hierarchical probit model}
\label{sec:ep_overview}

The dual hierarchical representation in Proposition~\ref{prop:Duality} expresses $\rt_m(u;\Sigma,\nu)$ as the marginal likelihood of a hierarchical probit model.
That is,
\begin{equation}
\label{eq:dual_target_likelihood}
\rt_m(u;\Sigma,\nu)
=
\iint p(\beta)\,p(\lambda)
\prod_{i=1}^m f_i(\beta,\lambda)\,d\beta\,d\lambda,
\end{equation}
where $p(\beta)=\phi_m(\beta;0,\Omega)$, $p(\lambda)=\Ga\!\left(\lambda;\nu/2,\nu/2\right)$, and $
f_i(\beta,\lambda)=\Phi(x_i^\top\beta+\kappa_i\sqrt\lambda)$, so that the original problem is transformed into a marginal likelihood computation.
In this paper, we focus on the EP approximation of such a marginal likelihood, motivated by its empirical accuracy in related settings \citep{cunningham2011gaussian,braunstein2017analytic,fasano2025multivariate,zhou2026bayesian}.
This section thus recalls the main principles of EP for marginal likelihood approximation and introduces the two EP approximations developed in the following sections.

The right-hand side of Equation~\eqref{eq:dual_target_likelihood} represents the normalizing constant of the posterior density associated with the dual hierarchical model of Proposition~\ref{prop:Duality}
\begin{equation}
\label{eq:exact_ep_target_posterior}
   p(\beta,\lambda\mid y_{1:m})
   \propto
   p(\beta)\,p(\lambda)\prod_{i=1}^m f_i(\beta,\lambda),
\end{equation}
where the observed responses are fixed at $y_i=1$, $i=1,\ldots,m$.
EP approximates this posterior by replacing the exact factors with tractable site functions.
In its general form, the approximation has the structure
\begin{equation}
\label{eq:general_ep_approximation}
q_{\textsc{ep}}(\beta,\lambda)
\propto
q_0(\beta,\lambda)\prod_{i=1}^m q_i(\beta,\lambda),
\end{equation}
where $q_0(\beta,\lambda)$ is the EP site associated with the prior and $q_i(\beta,\lambda)$, $i=1,\ldots,m$, are the sites associated with the probit likelihood factors.
The form of these sites determines the tractable family in which the EP approximation lives.

The role of $q_0(\beta,\lambda)$ depends on the parametrization and on the chosen approximation family.
When the prior already belongs to the selected family, it can be kept exact, so that $q_0(\beta,\lambda)$ coincides with the true prior.
This is the case for the Gaussian-Gamma EP approximation in Section~\ref{sec:ep}, where $q_0(\beta,\lambda)=p(\beta)p(\lambda)$.
By contrast, in the structured Gaussian EP approximation of Section~\ref{sec:structured_ep}, we reparametrize the scale as $w=\sqrt{\lambda}$ and use a Gaussian approximation for the joint vector $\theta=(\beta^\top,w)^\top$.
The exact induced prior on $w$ is not Gaussian, and therefore the prior contribution for $w$ is also represented by an EP site, which is iteratively updated analogously to the EP likelihood sites.
Thus, the prior site $q_0(\beta,\lambda)$, or $q_0(\beta,w)$, should be viewed as part of the EP construction, not necessarily as the exact prior.

The likelihood sites $q_i(\beta,\lambda)$, $i=1,\ldots,m$, approximate the probit likelihood factors $f_i(\beta,\lambda)=\Phi(x_i^\top\beta+\kappa_i\sqrt{\lambda})$.
They are the main algorithmic component of EP, because their analytical form determines whether the three key components of the EP step (namely the cavity distributions, hybrid moments, and site updates) can be computed efficiently.
Indeed, at each EP sweep, the parameters for each site $i$ are updated by i) removing the $i$-th site from the current approximation, forming the \textit{cavity} distribution $q_{-i}(\beta,\lambda)\propto q_{\textsc{ep}}(\beta,\lambda)\,/\, q_{i}(\beta,\lambda)$; ii) reintroducing the corresponding exact factor, forming the \textit{hybrid} (or tilted) distribution $h_{i}(\beta,\lambda)\propto q_{-i}(\beta,\lambda)\, f_{i}(\beta,\lambda)$; and iii) matching selected moments of the hybrid distribution with the ones of the resulting updated global approximation $q_{\textsc{ep}}^{\new}(\beta,\lambda) \propto q_{-i}(\beta,\lambda)\, q_{i}^{\new}(\beta,\lambda)$.
The site parameters are refined sequentially until convergence according to this procedure.
See, e.g., \citet{minka2001expectation,vehtari2020expectation,anceschi2024scalable,zhou2026bayesian} for more details.

The two approximations developed below differ in the site structure used to make this moment-matching scheme tractable.  Gaussian-Gamma EP preserves the product structure of the prior in $(\beta,\lambda)$ and uses separable likelihood sites of the form
\[
q_i(\beta,\lambda)
=
\frac{1}{Z_i}\,
\tilde f_i^{(\beta)}(\beta)\,
\tilde f_i^{(\lambda)}(\lambda),
\qquad i=1,\ldots,m.
\]
This yields a global approximation of the form
\[
q_{\textsc{ep}}(\beta,\lambda)
=
q_{\textsc{ep}}(\beta)\,q_{\textsc{ep}}(\lambda)
=
\phi_m(\beta;\mu,\Gamma)\,\Ga(\lambda;a,b).
\]
Hence, the approximation retains the Gaussian-Gamma structure of the scale-mixture representation, at the price of enforcing posterior independence between $\beta$ and $\lambda$.
Structured Gaussian EP instead works with $w=\sqrt{\lambda}$ and approximates the posterior of the vector $\theta$ by a full Gaussian distribution.
In this parametrization, the probit likelihood factors become $f_i(\theta)=\Phi(a_i^\top\theta)$, with $a_i=(x_i^\top,\kappa_i)^\top$, and the corresponding EP likelihood sites are Gaussian kernels in the one-dimensional linear predictors $a_i^\top\theta$.
The non-Gaussian prior induced by the transformation $w=\sqrt{\lambda}$ is handled through an additional EP prior site. This approximation does not preserve the Gamma marginal distribution of the scale, but it can represent posterior dependence between $\beta$ and $w$.
After convergence, both EP schemes yield an approximation to the marginal likelihood in \eqref{eq:dual_target_likelihood},
obtained by replacing the factors in the integral representation with the EP analogs.
These approximations therefore represent estimates of the target Student-$t$ probability $\rt_m(u;\Sigma,\nu)$.
The precise expression of the EP marginal-likelihood estimate depends on the chosen site parametrization.
Sections~\ref{sec:ep} and~\ref{sec:structured_ep} give these expressions and the corresponding moment-matching updates for the Gaussian-Gamma and structured Gaussian approximations, respectively.

\section{Gaussian-Gamma EP} \label{sec:ep}

\subsection{Approximation family and site structure}

The Gaussian-Gamma EP we propose keeps the prior site exact by taking
\begin{equation}
\label{eq:gg_prior}
 q_0(\beta,\lambda)=p(\beta)p(\lambda),   
\end{equation}
and approximates each likelihood term \eqref{eq:f_i_likelihood} by a factorized site
\begin{equation}
  f_i(\beta,\lambda) \approx
  q_i(\beta,\lambda)
  =
  \frac{1}{Z_i}\,
  \tilde f_i^{(\beta)}(\beta)\,
  \tilde f_i^{(\lambda)}(\lambda),
  \qquad i=1,\ldots,m.
  \label{eq:site_product}
\end{equation}
Notice that these sites are not probability densities in $(\beta,\lambda)$, so $Z_i$ is not a normalizing constant, but a parameter that will be determined by the EP updates.
For the likelihood contribution of the $\beta$ component, one could start from the general Gaussian-kernel site
\begin{equation}
  \tilde f_i^{(\beta)}(\beta)
  \;=\;
  \exp\!\left\{-\frac{1}{2}\beta^\top Q_i \beta + r_i^\top \beta\right\},
  \label{eq:site_U_general}
\end{equation}
with natural parameters $Q_i \in \R^{m\times m}$ and $r_i \in \R^m$.
However, since the exact factor $f_i(\beta,\lambda)=\Phi(x_i^\top \beta + \kappa_i\sqrt\lambda)$ depends on $\beta$ only through the scalar projection $z_i = x_i^\top \beta$, standard results for Gaussian EP sites with one-dimensional linear predictors imply that the natural parameters have the rank-one form $Q_i = \tau_i\,x_ix_i^\top$ and $r_i = \eta_i\,x_i$, for scalar parameters $\tau_i$ and $\eta_i$ \citep{seeger2007bayesian,anceschi2024scalable,zhou2026bayesian}.
This implies that $\tilde f_i^{(\beta)}(\beta)$ is parametrized only by the two scalar quantities $\tau_i$ and $\eta_i$, and can be rewritten as
\begin{equation}
  \tilde f_i^{(\beta)}(\beta)
  \;=\;
  \exp\!\left\{- \frac{1}{2}\tau_i (x_i^\top\beta)^2 + \eta_i (x_i^\top\beta)\right\}
  \;=\;
  \exp\!\left\{- \frac{1}{2}\tau_i z_i^2 + \eta_i z_i\right\} = \tilde f_i^{(z_i)}(z_i).
  \label{eq:site_U_scalar}
\end{equation}
For the likelihood contribution of the scale variable $\lambda$, since the prior is Gamma, we use a Gamma-kernel site,
\begin{equation}
  \tilde f_i^{(\lambda)}(\lambda)=\lambda^{\rho_i}\exp(-\zeta_i\lambda).
  \label{eq:site_lam}
\end{equation}
Combining these sites with the independent prior in~\eqref{eq:DualStudentPrior} gives the global approximation
\begin{equation}
  q_{\textsc{ep-gg}}(\beta,\lambda) = q_{\textsc{ep-gg}}(\beta) \cdot q_{\textsc{ep-gg}}(\lambda) = \phi_m(\beta;\mu,\Gamma)\cdot\Ga(\lambda;a,b),
  \label{eq:q_family}
\end{equation}
with $\Gamma = Q^{-1}$ and $\mu = \Gamma r$, where $Q=\Omega^{-1} + \sum_{i=1}^m \tau_ix_ix_i^\top$ and $r=\sum_{i=1}^m \eta_ix_i$, while $a = \nu/2 + \sum_{i=1}^m \rho_i$ and $b = \nu/2 + \sum_{i=1}^m \zeta_i$.
These follow from the fact that, since both the prior and the EP likelihood sites factorize, also the EP posterior factorizes, with
\begin{equation} \label{eq:ep:kernel:gauss}
q_{\textsc{ep-gg}}(\beta) \propto p(\beta) \prod_{i=1}^m \tilde f_i^{(\beta)}(\beta) \propto \exp\left\{- \frac{1}{2}\beta^\top Q \beta + \beta^\top r \right\},
\end{equation}
and
\begin{equation} \label{eq:ep:kernel:gamma}
q_{\textsc{ep-gg}}(\lambda) \propto p(\lambda) \prod_{i=1}^m \tilde f_i^{(\lambda)}(\lambda) \propto \lambda^{a-1}\exp\left\{- b \lambda\right\},
\end{equation}
leading thus to \eqref{eq:q_family}.
The parameters $(Z_i,\tau_i,\eta_i,\rho_i,\zeta_i)$, $i=1,\ldots,m$, are then sequentially refined by enforcing the EP moment-matching conditions, which are discussed in detail in Section \ref{sec:moment_matching}.
The site factorization in~\eqref{eq:site_product} is the defining approximation of Gaussian-Gamma EP and simplifies the EP updates at the cost of ignoring any posterior dependence between $\beta$ and $\lambda$.

To approximate the Student-$t$ probability in~\eqref{eq:def:pr}, Gaussian-Gamma EP retains the exact prior through the site $q_0(\beta,\lambda)$ defined in~\eqref{eq:gg_prior} and replaces each likelihood factor $f_i(\beta,\lambda)$ in the dual representation \eqref{eq:dual_target_likelihood} by the corresponding EP site $q_i(\beta,\lambda)$.
At convergence, this gives
\begin{equation}
    \label{eq:EPmarginalLik}
    \widehat{\rt}^{\textsc{gg}}_m(u;\Sigma,\nu)
    =
    \iint q_0(\beta, \lambda)
    \prod_{i=1}^m q_i(\beta,\lambda)\, d\beta\, d\lambda
    =
    \frac{Z_q^{\textsc{gg}}}{\prod_{i=1}^m Z_i},
\end{equation}
or, equivalently,
\begin{equation}
    \label{eq:logEPmarginalLik}
    \log \widehat{\rt}^{\textsc{gg}}_m(u;\Sigma,\nu) = \log Z_q^{\textsc{gg}} - \sum_{i=1}^m \log Z_i,
\end{equation}
where
\begin{equation}
    \label{eq:Zq_def_explicit}
    Z_q^{\textsc{gg}}
    =
    \iint p(\beta)\,p(\lambda)
    \prod_{i=1}^m \tilde f_i^{(\beta)}(\beta)\,\tilde f_i^{(\lambda)}(\lambda)\, d\beta\, d\lambda
\end{equation}
denotes the normalizing constant of the global Gaussian-Gamma kernel obtained by combining the prior factors with the EP unnormalized site kernels.
The next result gives $Z_q^{\textsc{gg}}$ in closed form. 
Its proof is reported in Appendix~\ref{app:proof_gg_global_normalizer}.

\begin{proposition}[Global normalizer for Gaussian-Gamma EP]
\label{prop:gg_global_normalizer}
For the Gaussian-Gamma approximation defined by
\eqref{eq:gg_prior}--\eqref{eq:site_product}, using the same notation as above, it holds
\begin{equation}
\label{eq:logZq_gg}
  \log Z_q^{\textsc{gg}}
  =
  -\frac12\log|\Omega|
  +\frac12\log|\Gamma|
  +\frac12 r^\top\mu
  +\frac\nu2\log\!\left(\frac\nu2\right)
  -\log\Gamma\!\left(\frac\nu2\right)
  +\log\Gamma(a)-a\log b.
\end{equation}
\end{proposition}
Proposition \ref{prop:gg_global_normalizer} ensures that, after the algorithm has converged, the EP approximation of the log-probability \eqref{eq:def:pr} can be easily computed using \eqref{eq:logEPmarginalLik}.
Moreover, $|\Omega|$ is computable at $\mathcal{O}(m)$ cost in the preprocessing step, since $\Omega$ is diagonal, while $|\Gamma|$ is maintained online during the algorithm, at no additional cost.
More details are available in the Supplementary Material.
The key point now is to show that the EP parameters can be updated efficiently, ensuring the feasibility of the EP procedure.
The site updates, together with the main needed quantities, are then described in the following section.

\subsection{Cavity, hybrid distribution, and site update}
\label{sec:moment_matching}

 We now derive the local EP updates for the Gaussian-Gamma approximation.
At each EP sweep, the parameters $(Z_i,\tau_i,\eta_i,\rho_i,\zeta_i)$ of all sites $i=1,\ldots,m$ are updated so that the normalizing constant and the moments that characterize the approximating distribution match those of the hybrid distribution.
To do this, one first computes the cavity distribution by removing site $i$ from the current
approximation
\begin{equation}
  q_{-i}(\beta,\lambda)
  \;\propto\;
  \frac{q_{\textsc{ep-gg}}(\beta,\lambda)}{q_i(\beta,\lambda)}
  \;\propto\;
  \frac{q_{\textsc{ep-gg}}(\beta)}{\tilde f_i^{(\beta)}(\beta)}
  \frac{q_{\textsc{ep-gg}}(\lambda)}{\tilde f_i^{(\lambda)}(\lambda)},
\end{equation}
so that, by standard properties of ratios of densities in exponential families,
\begin{equation}
  q_{-i}(\beta,\lambda)
  \;=\;
  \phi_m\!\left(\beta;\mu_{-i},\Gamma_{-i}\right)
  \cdot
  \Ga(\lambda;a_{-i},b_{-i}),
  \label{eq:cavity_joint}
\end{equation}
with $\Gamma_{-i}=Q_{-i}^{-1}$, $\mu_{-i}=Q_{-i}^{-1} r_{-i}$, $a_{-i} = a - \rho_i$, and $b_{-i} = b - \zeta_i$, where $Q_{-i}=Q-\tau_i x_i x_i^\top$ and $r_{-i}=r-\eta_i x_i$ are the natural parameters of the Gaussian part of the cavity.
Then, the hybrid distribution is computed as
\begin{equation}
  h_i(\beta,\lambda)
  \;=\;
  \dfrac{1}{\widetilde Z_i}
  f_i(\beta,\lambda)\,q_{-i}(\beta,\lambda)
  \;=\;
  \dfrac{1}{\widetilde Z_i}
  \Phi\!\left(x_i^\top \beta + \kappa_i\sqrt\lambda\right)
  \phi_m\!\left(\beta;\mu_{-i},\Gamma_{-i}\right)
  \Ga(\lambda;a_{-i},b_{-i}),
  \label{eq:tilted_joint}
\end{equation}
where the normalizing constant $\widetilde Z_i=\iint \Phi\!\left(x_i^\top \beta + \kappa_i\sqrt\lambda\right)
  \phi_m\!\left(\beta;\mu_{-i},\Gamma_{-i}\right)
  \Ga(\lambda;a_{-i},b_{-i}) d\beta d\lambda$ can be obtained as in
Section~\ref{sec:tilted}.

Finally, let $q_i^\new(\beta,\lambda)$ be the updated site with
parameters $(Z_i^\new,\tau_i^\new,\eta_i^\new,\rho_i^\new,\zeta_i^\new)$.
The updated global EP approximation is $q_{\textsc{ep-gg}}^\new(\beta,\lambda) = q_i^\new(\beta,\lambda)q_{-i}(\beta,\lambda)/\widehat Z_i^\new$,\\ where $\widehat Z_i^\new = \iint q_i^\new(\beta,\lambda)q_{-i}(\beta,\lambda)\,d\beta\,d\lambda$.
Since this approximation factorizes between $\beta$ and $\lambda$, its two marginals are determined by the mean and covariance of $\beta$ and the mean and variance of $\lambda$. The update matches these moments to their counterparts under the hybrid $h_i(\beta,\lambda)$ and sets $\widehat Z_i^\new$ equal to the hybrid normalizing constant.
Specifically, we impose
\begin{equation}
    \label{eq:momentMatchingBetaSpace}
    \begin{cases}
    \widehat Z_i^\new = \widetilde Z_i\\ \vspace*{0.1cm}
    \E_{q_{\textsc{ep-gg}}^\new}\big(\beta\big) = \E_{h_i}\big(\beta\big)\\ \vspace*{0.1cm}
    \Cov_{q_{\textsc{ep-gg}}^\new}\big(\beta\big) = \Cov_{h_i}\big(\beta\big)\\ \vspace*{0.1cm}
    \E_{q_{\textsc{ep-gg}}^\new}\big(\lambda\big) = \E_{h_i}\big(\lambda\big)\\ \vspace*{0.1cm}
    \Var_{q_{\textsc{ep-gg}}^\new}\big(\lambda\big) = \Var_{h_i}\big(\lambda\big).
    \end{cases}
\end{equation}
Since, as anticipated, $f_i(\beta,\lambda)$ depends on $\beta$ only through $z_i=x_i^\top\beta$, the Gaussian part of the update can be performed in the scalar projection $z_i$. 
Under the current global Gaussian approximation, the marginal of $z_i = x_i^\top \beta$ is $q_{\textsc{ep-gg}}(z_i) = \phi(z_i; m_i, s_i^2)$, with $m_i = x_i^\top \mu$ and $s_i^2 = x_i^\top \Gamma x_i$, and is independent of $q_{\textsc{ep-gg}}(\lambda)$.
The corresponding cavity marginal is $q_{-i}(z_i) = \phi(z_i; m_{-i}, s_{-i}^2)$, with $s_{-i}^2 = 1/\tau_{-i}$, and $m_{-i} = \eta_{-i}/\tau_{-i}$, where
\begin{equation}
    \tau_{-i} = 1/s_i^2 - \tau_i,\qquad
    \eta_{-i} = m_i/s_i^2 - \eta_i.
    \label{eq:z_i_cavity_nat_params}
\end{equation}
Thus, the hybrid distribution on the $(z_i,\lambda)$ space is
\begin{equation}
  \label{eq:tilted_z_lambda}
  h_i(z_i,\lambda)
  \;=\;
  \frac{1}{\widetilde Z_i}
  \Phi(z_i + \kappa_i\sqrt\lambda)
  \phi(z_i;m_{-i},s_{-i}^2)
  \Ga(\lambda;a_{-i},b_{-i}).
\end{equation}
The EP site parameters are thus updated so that $\widehat Z_i^\new=\widetilde Z_i$ and the marginal means and variances of $z_i$ and $\lambda$ under the updated global EP approximation match those under the hybrid distribution \eqref{eq:tilted_z_lambda}.
The resulting expressions of the updated EP site parameters are reported in the following proposition.
The derivation is given in Appendix~\ref{app:proof_gg_site_update}.

\begin{proposition}[Gaussian-Gamma EP updates]
\label{prop:gg_site_update}
Let $\widetilde\mu_i^{(z_i)}=\E_{h_i}(z_i)$, $\widetilde v_i^{(z_i)}=\Var_{h_i}(z_i)$, $\widetilde\mu_i^{(\lambda)}=\E_{h_i}(\lambda)$, and $\widetilde v_i^{(\lambda)}=\Var_{h_i}(\lambda)$ be the moments of the hybrid density~\eqref{eq:tilted_z_lambda}, and let $a_{-i}$, $b_{-i}$, $\tau_{-i}$, and $\eta_{-i}$ be the cavity parameters as in \eqref{eq:cavity_joint}-\eqref{eq:z_i_cavity_nat_params}.
Then, the EP moment matching conditions give the following updated site parameters:
\begin{equation}
\label{eq:site_update_z}
  \tau_i^{\new}=\frac{1}{\widetilde v_i^{(z_i)}}-\tau_{-i},
  \qquad
  \eta_i^{\new}=\frac{\widetilde\mu_i^{(z_i)}}{\widetilde v_i^{(z_i)}}-\eta_{-i},
\end{equation}
and
\begin{equation}
\label{eq:site_update_lam}
  \rho_i^{\new}=\frac{(\widetilde\mu_i^{(\lambda)})^2}{\widetilde v_i^{(\lambda)}}-a_{-i},
  \qquad
  \zeta_i^{\new}=\frac{\widetilde\mu_i^{(\lambda)}}{\widetilde v_i^{(\lambda)}}-b_{-i}.
\end{equation}
Moreover, the corresponding site constant satisfies
\begin{align}
\label{eq:logZi_update_explicit}
  \log Z_i^{\new}
  ={}&
  \log \Psi(\eta_{-i}+\eta_i^{\new},\,\tau_{-i}+\tau_i^{\new})
  -
  \log \Psi(\eta_{-i},\,\tau_{-i}) \notag\\
  &\quad
  + a_{-i}\log b_{-i}
  - \log \Gamma(a_{-i})
  + \log \Gamma(a_{-i}+\rho_i^{\new}) \notag\\
  &\quad
  - (a_{-i}+\rho_i^{\new})\log(b_{-i}+\zeta_i^{\new})
  - \log \widetilde Z_i,
\end{align}
where
\begin{equation}
\label{eq:Psi_def}
  \Psi(\eta,\tau)
  =
  \int\exp\!\left\{\eta z-\frac12\tau z^2\right\}\,dz
  =
  \sqrt{\frac{2\pi}{\tau}}\exp\!\left\{\frac{\eta^2}{2\tau}\right\}.
\end{equation}
\end{proposition}

The only quantities in Proposition~\ref{prop:gg_site_update} not yet specified are the hybrid normalizer and moments.  
As shown in the following section, these are available in closed form up to evaluations of a univariate noncentral-$t$ distribution function.

\subsection{Hybrid normalizer and moments}
\label{sec:tilted}

In this section, we explain how to compute the hybrid moments and the normalizing constant needed for the EP updates introduced in Proposition~\ref{prop:gg_site_update}.
The key observation is that, as shown in Proposition \ref{prop:tilted_normalizer} below, the hybrid normalizer $\widetilde Z_i$ admits a closed-form expression as a noncentral-$t$ cdf.
\augu This expression also allows us to obtain the hybrid moments of both $z_i$ and $\lambda$.
The former follow from the first two derivatives of the log normalizer with respect to a generic Gaussian mean parameter $\xi$, evaluated at $\xi=m_{-i}$, and the latter from a shape-shift identity for the Gamma density.\ech\

We thus start by showing that the hybrid normalizer
\begin{equation}
\label{eq:tilted_normalizer_start}
\begin{split}
    \widetilde Z_i
    &=\iint \Phi\!\left(x_i^\top \beta + \kappa_i\sqrt\lambda\right)
    \phi_m\!\left(\beta;\mu_{-i},\Gamma_{-i}\right)
    \Ga(\lambda;a_{-i},b_{-i}) d\beta d\lambda\\
    &=
    \iint \Phi\!\bigl(z_i+\kappa_i\sqrt{\lambda}\bigr)\,
    \phi(z_i;m_{-i},s_{-i}^2)\,
    \Ga(\lambda;a_{-i},b_{-i})\,dz_i\,d\lambda,
\end{split}
\end{equation}
can be expressed as a noncentral-$t$ cdf, for which efficient algorithms are available \citep{lenth1989algorithm}. 
The proof is given in Appendix~\ref{app:proof_tilted_normalizer}.

\begin{proposition}[Hybrid normalizer]
\label{prop:tilted_normalizer}
The hybrid normalizer \eqref{eq:tilted_normalizer_start} satisfies
\begin{equation}
\widetilde Z_i
=
F_{\mathrm{nct}}\!\left(
\frac{\kappa_i}{\sqrt{1+s_{-i}^{2}}}\sqrt{\frac{a_{-i}}{b_{-i}}};\,
2a_{-i},\,-\frac{m_{-i}}{\sqrt{1+s_{-i}^2}}
\right),
\label{eq:tilted_normalizer_nct}
\end{equation}
where $F_{\mathrm{nct}}(\cdot;\nu,\delta)$ denotes the cdf of a noncentral-$t$
distribution with $\nu$ degrees of freedom and noncentrality parameter~$\delta$.
\end{proposition}

A similar argument applies to the hybrid marginal of $z_i$.
Integrating out $\lambda$ in \eqref{eq:tilted_z_lambda} yields
\begin{equation}
h_i(z_i)
\propto
\phi(z_i;m_{-i},s_{-i}^2)\,w_i(z_i),
\label{eq:tilted_z_weight_form}
\end{equation}
where
\begin{equation}
w_i(z_i)
=
\E_{\lambda\sim \mathrm{Ga}(a_{-i},b_{-i})}
\!\left(
\Phi\!\bigl(z_i+\kappa_i\sqrt{\lambda}\bigr)
\right).
\label{eq:weight_def_sec5}
\end{equation}

\begin{corollary}[Hybrid marginal of the projected Gaussian component]
\label{cor:hybrid_marginal}
For every fixed $z_i\in\mathbb R$,
\begin{equation}
w_i(z_i)
=
F_{\mathrm{nct}}\!\left(
\kappa_i\sqrt{\frac{a_{-i}}{b_{-i}}};
\,2a_{-i},\,-z_i
\right).
\label{eq:weight_closed_form_sec5}
\end{equation}
Consequently,
\begin{equation}
h_i(z_i)
\propto
\phi(z_i;m_{-i},s_{-i}^2)\,
F_{\mathrm{nct}}\!\left(
\kappa_i\sqrt{\frac{a_{-i}}{b_{-i}}};
\,2a_{-i},\,-z_i
\right).
\label{eq:tilted_z_nct_form}
\end{equation}
\end{corollary}

The proof is given in Appendix~\ref{app:proof_hybrid_marginal}.
Corollary \ref{cor:hybrid_marginal} reveals some interesting analogies between the hybrid marginal of $z_i$ and the families of skew-elliptical \citep{branco2001general} and selection \citep{ArellanoValleBrancoGenton2006} distributions.
Equation \eqref{eq:tilted_z_nct_form} shows that the hybrid marginal of $z_i$ takes the form of a Gaussian density modulated by a noncentral Student-$t$ cdf.
A similar product form arises in the skew-normal and skew-$t$ distributions studied by \citet{AzzaliniCapitanio1999,AzzaliniCapitanio2003}, where the modulating factors are a Gaussian cdf and a central Student-$t$ cdf, respectively.
In both cases, however, the variable of interest enters the modulating cdf through its argument, whereas in~\eqref{eq:tilted_z_nct_form} the argument is fixed and $z_i$ enters through the noncentrality parameter $-z_i$.

Moreover, conditionally on $\lambda$, the hybrid reduces to
\begin{equation} \label{eq:cond:distr:tilded}
    h_i(z_i \mid \lambda) \propto
    \phi(z_i;\, m_{-i}, s_{-i}^2)\cdot \Phi\!\left(z_i + \kappa_i\sqrt{\lambda}\right),
\end{equation}
which is an extended skew-normal (ESN) kernel \citep[see e.g., ][Sec.~2.2]{AzzaliniCapitanio2013}.
Equivalently, using the definition given in \citet{GonzalezFarias2004}, \eqref{eq:cond:distr:tilded} is the kernel of a $\mathrm{CSN}_{1,1}$ distribution. 
See also \citet{ArellanoValleBrancoGenton2006} for a unified view.
Therefore, the marginal distribution~\eqref{eq:tilted_z_nct_form}, obtained by integrating out $\lambda \sim \mathrm{Ga}(a_{-i}, b_{-i})$, is proportional to a mixture of ESN kernels in which the mixing variable enters only in the shift of the modulating factor $\Phi(\cdot)$.
This structure also presents analogies with the class of scale mixtures of CSN introduced by \citet{KimRyuMallickGenton2014}.
The main difference is that, in their construction, the mixing variable rescales the Gaussian kernel, whereas here the Gaussian kernel is fixed and $\lambda$ enters through the shift $\kappa_i \sqrt{\lambda}$ inside $\Phi(\cdot)$.
In addition, \citet{KimRyuMallickGenton2014} show, via their Lemma~2, that Gamma mixtures of CSNs with non-zero shift parameter produce a noncentral multivariate $t$ cdf as the modulating factor, a result structurally related to~\eqref{eq:tilted_z_nct_form}, although the two families maintain clear differences.
The marginal density in~\eqref{eq:tilted_z_nct_form} therefore suggests a nonstandard
selection-type skewed structure that arises naturally from the EP approximation of the multivariate Student-$t$ cdf.

As shown in Proposition \ref{prop:z_moments} below, the needed moments of $h_i(z_i)$ can be computed by exploiting partial derivatives of the normalizing constant.
Indeed, define
\begin{equation}
G_i(\xi,\alpha)
=
F_{\mathrm{nct}}\!\left(
\frac{\kappa_i}{\sqrt{1+s_{-i}^2}}\sqrt{\frac{\alpha}{b_{-i}}};\,
2\alpha,\,-\frac{\xi}{\sqrt{1+s_{-i}^2}}
\right),
\label{eq:Gi_def}
\end{equation}
where $s_{-i}^2$, $b_{-i}$, and $\kappa_i$ are held fixed.
By Proposition~\ref{prop:tilted_normalizer},
$\widetilde Z_i=G_i(m_{-i},a_{-i})$.
The mean and variance of the hybrid density of $z_i$ admit the following expressions.

\begin{proposition}[Hybrid moments of $z_i$]
\label{prop:z_moments}
Let $\psi_i(\xi)=\log G_i(\xi,a_{-i})$.
Then the hybrid moments of $z_i$ satisfy
\begin{equation}
\label{eq:z_mean_from_psi}
  \widetilde\mu_i^{(z_i)}=m_{-i}+s_{-i}^2\psi_i'(m_{-i}),
\end{equation}
and
\begin{equation}
\label{eq:z_var_from_psi}
  \widetilde v_i^{(z_i)}=s_{-i}^2+(s_{-i}^2)^2\psi_i''(m_{-i}).
\end{equation}
\end{proposition}
The proof is given in Appendix~\ref{app:proof_z_moments}.
In our implementation, the derivatives of $\psi_i$ are evaluated by central finite differences on the log scale:
\begin{align}
\psi_i'(m_{-i})
&\approx
\frac{\log G_i(m_{-i}+h,\,a_{-i})-\log G_i(m_{-i}-h,\,a_{-i})}{2h},
\label{eq:fd_first}
\\[4pt]
\psi_i''(m_{-i})
&\approx
\frac{\log G_i(m_{-i}+h,\,a_{-i})-2\log G_i(m_{-i},\,a_{-i})+\log G_i(m_{-i}-h,\,a_{-i})}{h^2},
\label{eq:fd_second}
\end{align}
\augu
with $h=h_0\max\{1,|m_{-i}|,\sqrt{s_{-i}^2}\}$ and $h_0=10^{-4}$.
This heuristic scales the perturbation to the cavity mean and standard deviation, while retaining an absolute lower bound
when both are small.
\ech\

Finally, the hybrid mean $\tilde\mu_i^{(\lambda)}=\E_{h_i}\big(\lambda\big)$ and variance $\tilde v_i^{(\lambda)}=\Var_{h_i}(\lambda)$ of $\lambda$ required for the Gamma site update are determined by the following proposition.

\begin{proposition}[Hybrid moments of $\lambda$]
\label{prop:lambda_moments}
For any $r\ge0$,
\begin{equation}
\E_{h_i}(\lambda^r)
=
\frac{1}{b_{-i}^r}
\frac{\Gamma(a_{-i}+r)}{\Gamma(a_{-i})}\,
\frac{G_i(m_{-i},\,a_{-i}+r)}{G_i(m_{-i},\,a_{-i})}.
\label{eq:lambda_shape_shift}
\end{equation}
\end{proposition}
The proof is given in Appendix~\ref{app:proof_lambda_moments}.  In particular, {\augu for $r = 1,2,$}
\begin{align}
\E_{h_i}(\lambda)
&=
\frac{a_{-i}}{b_{-i}}
\frac{G_i(m_{-i},\,a_{-i}+1)}{G_i(m_{-i},\,a_{-i})},
\label{eq:lambda_mean}
\\[4pt]
\E_{h_i}(\lambda^2)
&=
\frac{a_{-i}(a_{-i}+1)}{b_{-i}^2}
\frac{G_i(m_{-i},\,a_{-i}+2)}{G_i(m_{-i},\,a_{-i})}.
\label{eq:lambda_second_moment}
\end{align}
The results above complete the Gaussian-Gamma EP construction. Proposition~\ref{prop:gg_site_update} gives the site updates, while Propositions~\ref{prop:tilted_normalizer}--\ref{prop:lambda_moments} provide the hybrid normalizer and moments required to perform them.
After convergence, the logarithm of the target Student-$t$ probability is approximated as in \eqref{eq:logEPmarginalLik}.

\section{Structured Gaussian EP}
\label{sec:structured_ep}
 
The Gaussian-Gamma EP approximation of Section~\ref{sec:ep} preserves the Gaussian-Gamma scale-mixture structure by using the factorized family $q_{\textsc{ep-gg}}(\beta,\lambda)=\phi_m(\beta;\mu,\Gamma)\,\Ga(\lambda;a,b)$.
This choice leads to noncentral-$t$ hybrid normalizers, but it also imposes posterior independence between $\beta$ and $\lambda$.
As illustrated in the numerical experiments of Section~\ref{sec:numerical_experiments}, this can lead to inaccuracies in some settings, especially for non-tail probabilities.
We therefore describe an alternative structured Gaussian EP approximation that takes a full Gaussian approximation over a transformed joint latent vector and treats the exact prior on the transformed scale variable as an additional EP site, thereby capturing posterior dependence between $\beta$ and the scale without abandoning the rank-one Gaussian site structure for the likelihood terms.

\subsection{Approximation family and site structure}
\label{sec:structured_family}

To lighten the notation, throughout this section $(\tau_i,\eta_i,Z_i)$ denote the approximate likelihood site parameters of the structured Gaussian EP.
They play the same role as the corresponding quantities in Section~\ref{sec:ep}, but refer to the alternative construction considered here. The algorithm under consideration will always be clear from the context.

Letting $w = \sqrt{\lambda}$ and recalling that $\lambda \sim \mathrm{Ga}(\nu/2,\nu/2)$, the change of variables $w=\sqrt{\lambda}$ yields the density
\begin{equation}
\label{eq:w_prior_density}
  p_w(w)
  = 2w\,\Ga\!\left(w^2;\frac{\nu}{2},\frac{\nu}{2}\right)
  = \frac{2(\nu/2)^{\nu/2}}{\Gamma(\nu/2)}
    w^{\nu-1}\exp\!\left(-\frac{\nu}{2} w^2\right), \qquad w>0,
\end{equation}
which is a Nakagami density on $(0,\infty)$ \citep{nakagami1960m}.
The dual representation~\eqref{eq:joint_model_beta_reparam} can then be written as
\begin{equation}
\label{eq:dual_w_representation}
  \rt_m(u;\Sigma,\nu)
  = \int_0^\infty\int_{\R^m}
      p(\beta)\,p_w(w)
      \prod_{i=1}^m \Phi\!\left(x_i^\top\beta+\kappa_i w\right)
      \,d\beta\,dw,
\end{equation}
{\augu with $p(\beta) = \phi_m(\beta;0,\Omega)$ as defined in \eqref{eq:dual_target_likelihood}.}  Let $\theta = (\beta^\top, w)^\top \in \mathbb{R}^{m}\times (0,\infty)$,
$a_i = (x_i^\top,\kappa_i)^\top \in \mathbb{R}^{m+1}$, and write
$z_i=a_i^\top\theta$, so that the likelihood terms can be written as
$f_i(\theta)=\Phi(z_i)=f_i^{(z_i)}(z_i)$. Below, we use $\theta$ for the
augmented parameter vector, while $\beta$ and $w$ denote its corresponding
blocks when needed.
The structured Gaussian EP approximation is obtained by replacing the likelihood factors \(f_i(\theta)\), \(i=1,\ldots,m\), and the non-Gaussian prior factor \(p_w(w)\)
in the unnormalized posterior of the dual model
\begin{equation}
\label{eq:structured_exact_posterior}
    p(\theta\mid y_{1:m}) \propto p(\beta)\,p_w(w)
      \prod_{i=1}^m f_i(\theta),
\end{equation}
by EP
sites
\[
  q_i(\theta)=\frac{1}{Z_i}\widetilde f_i(\theta),\quad i=1,\ldots,m,
  \qquad
  q_w(w)=\frac{1}{Z_w}\widetilde f_w(w),
\]
where
\[
  \widetilde f_i(\theta)
  =
  \exp\!\left\{
    -\tfrac12\tau_i(a_i^\top\theta)^2+
    \eta_i(a_i^\top\theta)
  \right\}
  =
  \widetilde f_i^{(z_i)}(z_i),\qquad
  \widetilde f_w(w)
  =
  \exp\!\left\{-\tfrac12\tau_w w^2+\eta_w w\right\}.
\]
Thus
\begin{equation}
\label{eq:structured_kernel}
  q_{\textsc{ep-sg}}(\theta)
  \propto
  p(\beta)\,
  q_w(w)
  \prod_{i=1}^m q_i(\theta).
\end{equation}
The prior site $q_w(w)$ is associated with the non-Gaussian prior factor $p_w(w)$. 
Like the approximate likelihood sites, $q_w$ is proportional to a Gaussian kernel.
Its site constant $Z_w$ is determined by the EP update and  contributes to the marginal-likelihood approximation.
The structured Gaussian EP approximation is then a full Gaussian in $\theta$,
\begin{equation}
\label{eq:structured_global_q}
  q_{\textsc{ep-sg}}(\theta)=\phi_{m+1}(\theta;\mu_\theta,V),
\end{equation}
where
\begin{equation}
\label{eq:structured_global_params}
  V
  =
  \left(P_\beta
  +
  \tau_w e_we_w^\top
  +
  \sum_{i=1}^m \tau_i a_i a_i^\top\right)^{-1},
  \qquad
  \mu_\theta
  =
  V\left(\eta_w e_w
  +
  \sum_{i=1}^m \eta_i a_i\right),
\end{equation}
and
\[
e_w=(0,\ldots,0,1)^\top\in\R^{m+1},\qquad P_\beta=
\begin{pmatrix}
\Omega^{-1} & 0 \\
0 & 0
\end{pmatrix}.
\]
Unlike Gaussian-Gamma EP, this approximation does not impose posterior independence between $\beta$ and $w$.
Moreover, each likelihood site, both exact and approximate, depends on $\theta$ only through the scalar projection $z_i = a_i^\top\theta$.
By the same projection argument used in Section~\ref{sec:moment_matching}, the moment matching required to update the likelihood sites can then be performed in the projected one-dimensional space of $z_i$.
Analogously, the update of $\tau_w$ and $\eta_w$ is done by matching moments in the one-dimensional space of $w$. Thus, all site updates remain one-dimensional.
Details on the site updates are presented in the following sections.

As in the Gaussian-Gamma construction, after convergence the EP approximation to the target probability is obtained by replacing the exact factors in the dual marginal likelihood with the corresponding EP sites. Therefore, the structured Gaussian EP approximation is
\begin{equation}
\label{eq:sg_ep_marginal_likelihood}
\widehat{\rt}_m^{\textsc{sg}}(u;\Sigma,\nu)
=
\int_{\mathbb R^{m+1}}
p(\beta)\,
q_w(w)
\prod_{i=1}^m q_i(\theta)
\,d\theta,
\end{equation}
or, equivalently,
\begin{equation}
\label{eq:sg_ep_log_marginal_likelihood}
\log \widehat{\rt}_m^{\textsc{sg}}(u;\Sigma,\nu)
=
\log Z_q^{\textsc{sg}}
-
\log Z_w
-
\sum_{i=1}^m \log Z_i,
\end{equation}
where
\begin{equation}
\label{eq:sg_Zq_def}
Z_q^{\textsc{sg}}
=
\int_{\mathbb R^{m+1}}
p(\beta)\,
\widetilde f_w(w)
\prod_{i=1}^m \widetilde f_i(\theta)
\,d\theta
\end{equation}
is available in closed form, as shown by the following proposition, whose proof is in Appendix \ref{app:proof_sg_global_normalizer}.

\begin{proposition}[Global normalizer for structured Gaussian EP]
\label{prop:sg_global_normalizer}
For the structured Gaussian approximation defined above, let $V$ and $\mu_\theta$ be as in \eqref{eq:structured_global_params}, $\Omega$ as in Proposition~\ref{prop:Duality}, and  $r = \eta_w e_w+\sum_{i=1}^m\eta_i a_i$.
Then
\begin{equation}
\label{eq:sg_Zq_closed}
\log Z_q^{\textsc{sg}}
=
\frac12\log(2\pi)
-
\frac12\log|\Omega|
+
\frac12\log|V|
+
\frac12 r^\top \mu_\theta.
\end{equation}
\end{proposition}

\subsection{Likelihood-site update}
\label{sec:structured_likelihood_update}

We first consider the update of approximate likelihood sites, which, as anticipated, can be performed in the one-dimensional projected space of $z_i=a_i^\top\theta$.
Writing $q_i^{(z_i)}(z_i)=\widetilde f_i^{(z_i)}(z_i)\,/\,Z_i$, the site parameters $(\tau_i,\eta_i,Z_i)$ are updated to $(\tau_i^\new,\eta_i^\new,Z_i^\new)$ so that the normalizing constant and the first two moments of the updated projected approximation
$
q_{\textsc{ep-sg}}^\new(z_i)
\propto
q_{-i}(z_i)\,
q_i^{(z_i),\new}(z_i)
$
match those of the hybrid density
$
h_i(z_i)
\propto
q_{-i}(z_i)\,
f_i^{(z_i)}(z_i),
$
where $q_{-i}(z_i)\propto q_{\textsc{ep-sg}}(z_i)\, /\, q_i^{(z_i)}(z_i)$ is the cavity density and $q_{\textsc{ep-sg}}(z_i)$ is the marginal EP density of $z_i$.
By \eqref{eq:structured_global_q},  $q_{\textsc{ep-sg}}(z_i)=\phi(z_i; m_i, s_i^2)$, with $m_i=a_i^\top \mu_\theta$ and $s_i^2=a_i^\top V a_i$.
The corresponding cavity marginal is $q_{-i}(z_i)=\phi(z_i;m_{-i},s_{-i}^2)$, with $s_{-i}^2=1/\tau_{-i}$ and $m_{-i}=\eta_{-i}/\tau_{-i}$, where the natural parameters are given by
\begin{equation}
\label{eq:structured_likelihood_cavity}
  \tau_{-i} = \frac{1}{s_i^2}-\tau_i,
  \qquad
  \eta_{-i} = \frac{m_i}{s_i^2}-\eta_i.
\end{equation}
The corresponding hybrid distribution in the projected space is
\begin{equation}
\label{eq:structured_likelihood_hybrid}
  h_i(z_i)
    =
    \frac{1}{\widetilde Z_i}
    f_i^{(z_i)}(z_i)\,q_{-i}(z_i)
    =
    \frac{1}{\widetilde Z_i}
    \Phi(z_i)\,\phi(z_i;m_{-i},s_{-i}^2),
\end{equation}
where $\widetilde Z_i$ is its normalizing constant.
The same argument leading to the site updates for the Gaussian likelihood sites in Proposition~\ref{prop:gg_site_update} gives the likelihood site updates in this structured Gaussian EP approximation, so that, calling $\widetilde\mu_i^{(z_i)}=\E_{h_i}(z_i)$, $\widetilde v_i^{(z_i)}=\Var_{h_i}(z_i)$,
\begin{align}
\label{eq:structured_probit_site_update}
  \tau_i^{\new}
  &=
  \frac{1}{\widetilde v_i^{(z_i)}}-\tau_{-i},
  \qquad
  \eta_i^{\new}
  =
  \frac{\widetilde\mu_i^{(z_i)}}{\widetilde v_i^{(z_i)}}-\eta_{-i},\\
  \label{eq:structured_probit_logZi}
  \log Z_i^{\new}
  &=
  \log\Psi(\eta_{-i}+\eta_i^{\new},\,\tau_{-i}+\tau_i^{\new})
  -
  \log\Psi(\eta_{-i},\,\tau_{-i})
  -
  \log\widetilde Z_i.
\end{align}
Thus, for the likelihood EP updates one needs to compute $\widetilde\mu_i^{(z_i)}$, $\widetilde v_i^{(z_i)}$, and $\widetilde Z_i$.
Crucially, all these quantities are available in closed form, since the hybrid density \eqref{eq:structured_likelihood_hybrid} is a univariate ESN distribution \citep[Sec.~2.2]{AzzaliniCapitanio2013}, as shown by the following Proposition.

\begin{proposition}[ESN representation of the hybrid \texorpdfstring{$h_i(z_i)$}{h_i}]
\label{prop:structured_likelihood_moments}
The hybrid density \eqref{eq:structured_likelihood_hybrid} is a univariate ESN density \citep[][Sec.~2.2]{AzzaliniCapitanio2013} with parameters
$\left(m_{-i}, s_{-i}^2, s_{-i}, c_i\right)$ where $c_i=m_{-i}/\sqrt{1+s_{-i}^2}$.
It follows that its normalizing constant is
\begin{equation}
\label{eq:structured_probit_tilt_Z}
  \widetilde Z_i
  =
  \Phi(c_i),
\end{equation}
while its first two moments are equal to 
\begin{align}
\label{eq:structured_probit_mean}
  \widetilde\mu_i^{(z_i)}
  &=
  m_{-i}
  +
  \frac{s_{-i}^2}{\sqrt{1+s_{-i}^2}}R_i,\\
\label{eq:structured_probit_var}
  \widetilde v_i^{(z_i)}
  &=
  s_{-i}^2
  -
  \frac{s_{-i}^4}{1+s_{-i}^2}R_i(c_i+R_i),
\end{align}
where $R_i=\phi\left(c_i\right)\,/\,\Phi\left(c_i\right)$.
\end{proposition}
The proof is given in Appendix~\ref{app:proof_structured_likelihood}. 
Hence, in contrast to Gaussian-Gamma EP, the $z_i$ likelihood-site update does not require noncentral-$t$ cdfs or numerical differentiation. The required projected hybrid moments are available in closed form through the inverse Mills ratio $R_i$ and cavity parameters.

\subsection{\texorpdfstring{$w$}{w}-site update}
\label{sec:structured_w_update}

We now consider the update of the EP site associated with the non-Gaussian prior factor $p_w(w)$.
\augu This update is performed only when $u\ne 0$.
Indeed, for $u= 0$, all $\kappa_i$ vanish and the approximate likelihood sites are independent of $w$.
Removing $q_w(w)$ therefore leaves a cavity kernel that is constant in $w$.
The $w$-site is thus kept fixed at its initial normalized Gaussian approximation, which integrates to one and hence does not affect the marginal likelihood estimate.
In this case, the exact likelihood is also independent of $w$.
Integrating out $w$ thus recovers the dual probit model~\eqref{eq:GaussianDualModel} with zero prior mean, yielding the well-known identity $\rt_m(0;\Sigma,\nu)=\Phi_m(0;\Sigma)$ for every $\nu>0$.\ech

The update is analogous to the likelihood-site update of
Section~\ref{sec:structured_likelihood_update}: one removes the current site, forms a hybrid distribution by reintroducing the exact factor, and then matches the normalizing constant and the first two moments in the one-dimensional variable being updated.
The difference is that the exact factor is now the prior density $p_w(w)$ rather than a probit likelihood term.
Under the current global approximation $q_{\textsc{ep-sg}}(\theta)=\phi_{m+1}(\theta;\mu_\theta,V)$, the marginal distribution of $w=e_w^\top\theta$ is $q_{\textsc{ep-sg}}(w)=\phi(w;m_w,s_w^2)$, with $m_w=e_w^\top \mu_\theta$ and $s_w^2=e_w^\top V e_w$.
Removing $q_w(w)$ gives the Gaussian cavity $q_{-w}(w)=\phi(w;m_{-w},s_{-w}^2)$, with $s_{-w}^2=1/\tau_{-w}>0$ and $m_{-w}=\eta_{-w}/\tau_{-w}$, where the natural parameters are given by
\[
  \tau_{-w} = \frac{1}{s_w^2}-\tau_w,
  \qquad
  \eta_{-w} = \frac{m_w}{s_w^2}-\eta_w.
\]
The corresponding hybrid distribution is
\begin{equation}
\label{eq:w_site_tilt}
  h_w(w)
  =
  \frac{1}{\widetilde Z_w}
  \phi(w;m_{-w},s_{-w}^2)\,p_w(w),
  \qquad w>0,
\end{equation}
where $\widetilde Z_w$ is the hybrid normalizing constant.
The following proposition, whose proof is immediate, shows that the quantities required for the EP update can be expressed in terms of three scalar integrals, which we evaluate by deterministic one-dimensional quadrature.

\begin{proposition}[Moments of \texorpdfstring{$h_w(w)$}{h_w}]
\label{prop:structured_w_moments}
Let $h_w(w)$ be the hybrid density in \eqref{eq:w_site_tilt}.
For $k=0,1,2$, define
\begin{align}
  J_k
  = &
  \int_0^\infty
  w^k\,\phi(w;m_{-w},s_{-w}^2)\,p_w(w)\,dw, 
  \label{eq:w_site_Jk_def}
  \\
  = &
  \frac{2(\nu/2)^{\nu/2}}{\Gamma(\nu/2)\sqrt{2\pi s_{-w}^2}}
  \int_0^\infty
  w^{k+\nu-1}
  \exp\left\{
    -\frac{(w-m_{-w})^2}{2s_{-w}^2}
    -\frac{\nu}{2}w^2
  \right\}dw, \label{eq:w_site_Jk_raw}
\end{align}
Then
\begin{equation}
\label{eq:w_site_moments_from_J}
  \widetilde Z_w=J_0,
  \qquad
  \widetilde\mu_w=\E_{h_w}(w)=\frac{J_1}{J_0},
  \qquad
  \widetilde v_w=\Var_{h_w}(w)
  =
  \frac{J_2}{J_0}
  -
  \left(\frac{J_1}{J_0}\right)^2 .
\end{equation}
\end{proposition}

As in Section~\ref{sec:structured_likelihood_update}, matching the mean and variance of the updated EP marginal $q_{\textsc{ep-sg}}^{\new}(w)$ to those of the hybrid distribution $h_w(w)$ gives
\begin{equation}
\label{eq:w_site_update}
  \tau_w^{\new}
  =
  \frac{1}{\widetilde v_w}-\tau_{-w},
  \qquad
  \eta_w^{\new}
  =
  \frac{\widetilde\mu_w}{\widetilde v_w}-\eta_{-w}.
\end{equation}
Finally, the site constant follows from the zeroth-moment consistency condition:
\begin{equation}
\label{eq:w_site_logZ}
  \log Z_w^{\new}
  =
  \log\Psi(\eta_{-w}+\eta_w^{\new},\,\tau_{-w}+\tau_w^{\new})
  -
  \log\Psi(\eta_{-w},\,\tau_{-w})
  -
  \log\widetilde Z_w.
\end{equation}

\subsection{Comparison with Gaussian-Gamma EP}
\label{sec:structured_discussion}
 
The two EP approximations differ primarily in the posterior structure they aim to retain. Gaussian-Gamma EP works in the original $(\beta,\lambda)$ parametrization and preserves the Gaussian-Gamma factorization of the prior, leading to a global approximation of the form $q(\beta,\lambda)=q(\beta)q(\lambda)$.
This choice keeps the scale-mixture structure explicit, but it prevents the approximation from representing posterior dependence between $\beta$ and $\lambda$.
Structured Gaussian EP instead uses the transformation $w=\sqrt{\lambda}$ and approximates
$(\beta^\top,w)^\top$ by a full Gaussian distribution.
This sacrifices the exact Gamma form of the scale, but allows posterior dependence between $\beta$ and the transformed scale $w$.

\augu
Gaussian–Gamma EP and structured Gaussian EP have the same leading-order computational complexity.
They maintain dense Gaussian covariance matrices of dimensions $m\times m$ and $(m+1)\times(m+1)$, respectively, requiring $\mathcal{O}(m^2)$ storage in both cases.
Each likelihood-site update involves a matrix–vector product and a rank-one covariance update, each costing $\mathcal{O}(m^2)$.
A sweep over the $m$ likelihood sites therefore costs $\mathcal{O}(m^3)$ for either algorithm.
The scalar calculations differ between the methods: Gaussian–Gamma EP uses univariate noncentral-$t$ evaluations, whereas structured Gaussian EP uses analytic probit-site moments and deterministic one-dimensional quadrature for the scale-prior site.
Treating these scalar numerical costs as bounded, their total contribution is $\mathcal{O}(m)$ per sweep and is asymptotically negligible relative to the covariance updates.
Including the $\mathcal{O}(m^3)$ preprocessing step, the overall computational cost is thus $\mathcal{O}((S+1)m^3)$ for $S$ sweeps.
Implementation details and pseudocode for both methods are provided in Supplementary Sections S1 and S2, with detailed computational cost analyses in Sections S1.3 and S2.1.\ech

\section{Numerical experiments}
\label{sec:numerical_experiments}

In this section, we evaluate the approximation accuracy and running time of the proposed Gaussian-Gamma EP and structured Gaussian EP. We compare these two algorithms with established, sampling-based alternatives for multivariate Student-$t$ probabilities: minimax exponential tilting~\citep[MET,][]{botev2015efficient}, the separation-of-variables algorithm
\citep[SOV,][]{genz1999numerical,genz2002comparison}, and the tile-low-rank algorithm \citep[TLR,][]{Cao2021}. We consider four simulation studies designed to assess performance across different combinations of the dimension $m$, the degrees of freedom $\nu$, the dependence structure $\Sigma$, and the threshold vector $u$. Each experimental configuration is replicated 30 times. For the sampling-based methods, the replicates quantify variability in both the probability estimates and computational times, whereas for the deterministic EP algorithms they are used only to assess variability in computational times.

We begin by describing the features shared across all experiments. In general, we consider dimensions $m\in\{64,256,512\}$ and two values of the degrees of freedom, $\nu\in\{5,20\}$, corresponding to relatively heavy and light tails, respectively.
We take the scale matrix $\Sigma$ to be a correlation matrix with one of the following three structures: constant correlation, $\Sigma=(1-\rho)I_m+ \rho\,\mathbf{1}_m\mathbf{1}_m^\top$, where $\mathbf{1}_m$ denotes the $m$-dimensional vector of ones and $\rho\in\{0.25,0.50,0.75\}$ (Type~A); random correlation matrices obtained by rescaling $A^\top A$ to unit diagonal, where $A\in\mathbb{R}^{2m\times m}$ has independent standard Gaussian entries (Type B); and random correlation matrices obtained by rescaling a draw from a Wishart distribution with $m+3$ degrees of freedom and identity scale matrix to unit diagonal (Type C). These matrices are generated once, ensuring that all methods are evaluated on exactly the same correlation structures. \augu Note that Type~C is particularly prone to ill-conditioning; for the specific matrices generated in our experiments, the condition number $\lambda_{\max}/\lambda_{\min}$ increases from $6.9\cdot10^{3}$ at $m=64$ to $1.6\cdot10^{6}$ at $m=512$. By comparison, the condition number is at most $1{,}537$ for Type~A and about $30$--$40$ for Type~B. We use correlation matrices to compare dependence structures at fixed marginal scales and under a common grid of upper integration limits. This choice entails no loss of generality for the evaluation of multivariate Student-$t$ probabilities, since any positive-definite scale matrix $\Sigma$ can be replaced by the corresponding correlation matrix provided that each threshold $u_i$ is divided by $\sqrt{\Sigma_{ii}}$. Finally, unless otherwise specified, we set $\varepsilon_{\mathrm{frac}}=0.5$ for both EP algorithms.\ech

As for the alternative methods, we ran MET with $10^4$ Monte Carlo samples (R package \texttt{TruncatedNormal}), while SOV and TLR were run using 20 batches of 500 samples, for the same total sample size of $10^4$ (R package \texttt{tlrmvnmvt}). \augu We initially ran TLR for all three matrix types. However, under the settings considered, it returned a Cholesky factorization error in every replicate for Types~B and~C. Accordingly, in what follows we report TLR results only for Type~A, whose constant-correlation structure is well suited to the low-rank approximation exploited by the method.\ech

In order to quantify the accuracy of the different methods, \augu given an estimate $\hat p$ of a target probability $p_0$, we compute the signed relative error on the log-probability scale, $\delta_{\log}=(\log\hat p-\log p_0)/|\log p_0|$, for each run, so that negative values correspond to underestimation. For completeness, the Supplementary Material also reports the relative error on the original probability scale, $\delta_p=(\hat p-p_0)/p_0=\exp\{\log\hat p-\log p_0\}-1$. The reference value $p_0$ depends on the type of correlation matrix. For Type~A matrices with $\rho\in[0,1)$, the probability $\rt_m(u;\Sigma,\nu)$ can be computed to high accuracy by numerical integration for any threshold vector $u\in\R^m$.
Indeed, let $Z_1\sim\Nor(0,1)$, $Z_2\sim\Nor_m(0,I_m)$ and $\lambda\sim\mathrm{Ga}(\nu/2,\nu/2)$ be mutually independent, and set $W=\sqrt{\rho}\,Z_1\,\mathbf{1}_m+\sqrt{1-\rho}\,Z_2$.
Then $W\sim\Nor_m(0,\Sigma)$ and $W/\sqrt{\lambda}\mid\lambda\sim\Nor_m(0,\Sigma/\lambda)$, so that $W/\sqrt{\lambda}\sim t_\nu(0,\Sigma)$ by
Proposition~\ref{prop:t:mix}.
Since the components of $W/\sqrt{\lambda}$ are conditionally independent given $(Z_1,\lambda)$, we obtain
\begin{equation}
	\label{eq:exact_constant_correlation}
	\rt_m(u;\Sigma,\nu)
	=\int_0^\infty\!\!
    \left 
    \lbrace
    \int_{-\infty}^{\infty}
    \prod_{i=1}^m\Phi
    \!\left(
   \frac{u_i\sqrt{\lambda}-\sqrt{\rho}\,z_1}{\sqrt{1-\rho}}
   \right)
   \phi(z_1)\,dz_1
   \right
   \rbrace
   \;\Ga\!\left(\lambda;\frac{\nu}{2},\frac{\nu}{2}\right)d\lambda .
\end{equation}
We evaluate~\eqref{eq:exact_constant_correlation} by adaptive quadrature with a relative tolerance of $10^{-10}$ and use the resulting value as the reference $p_0$ for Type~A. \ech MET, SOV, and TLR are also evaluated against this reference. For the Types~B and~C, no analogous expression is available, so we use MET as the reference owing to its well-known high accuracy in these settings. However, since MET is itself a Monte Carlo estimate, the errors computed against it necessarily include its sampling variability. \augu In particular, for Type~C with $m=512$, the MET estimates exhibit substantial Monte Carlo variability on the probability scale, so discrepancies relative to MET on that scale should be interpreted with caution and cannot be attributed solely to the EP approximations.\ech

Finally, we assess computational efficiency by reporting each method's elapsed time relative to MET. \augu For all methods, the reported time corresponds to one complete call and therefore includes matrix factorizations and any method-specific preprocessing, initialization, the iterative or sampling procedure itself, and the associated convergence checks. The proposed EP algorithms are implemented in C++ and called from R via Rcpp through the package \texttt{epmvt}\ech. All experiments were performed sequentially under Linux on an i7-14700K computer with 32 GB of memory.
\augu 
Both EP algorithms are run without damping (see Supplementary Sections~S1 and~S2) and for at most 100 sweeps. We initialize all likelihood sites to one by setting their natural parameters and log site constants to zero. In structured Gaussian EP, we initialize the $w$-site as a Gaussian density with the same mean and variance as $p_w(w)$.
Convergence is declared when the largest scale-free change in the site parameters is below $10^{-3}$, the absolute change in $\log\hat p$ between successive sweeps is below $10^{-6}$, and no required site update is skipped (see the Supplementary Material for further details).
These criteria were met in all runs of both EP algorithms.
All scripts required to reproduce the results are available in a dedicated GitHub repository (\url{https://github.com/fradenti/dual-pmvt}).\ech

\begin{figure}[!tp]
	\centering
	\includegraphics[width=1\linewidth,height=.8\textheight,keepaspectratio]{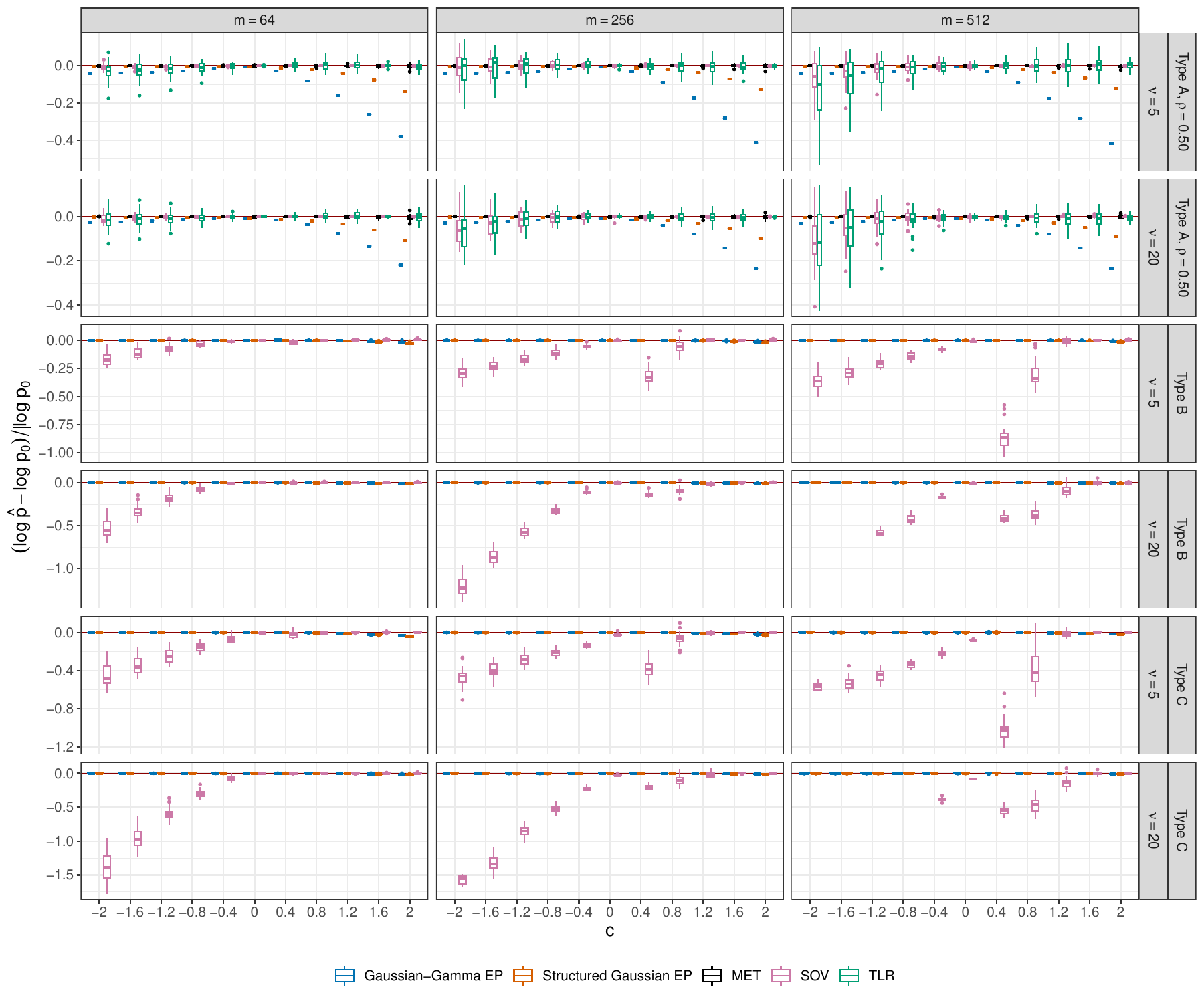}
	\caption{Constant-threshold scenario. Boxplots of the relative errors on the log-probability scale across 30 replicates, stratified by method, degrees of freedom, dimension, and correlation structure. Rows correspond to matrix type and degrees of freedom, while columns correspond to the dimension $m$. For Type~A, only $\rho=0.50$ is shown. The reference $p_0$ is obtained by adaptive quadrature for Type~A and is the MET estimate for Types~B and~C. The horizontal axis reports the eleven equally spaced threshold values $c\in[-2,2]$. Negative values indicate underestimation. Runs yielding non-finite estimates for SOV are omitted, while TLR is reported only for Type~A.}
	\label{fig:compact_constant_main_log}
\end{figure}

\augu
We now describe the four simulation studies in turn. For conciseness, the main text reports a subset of the results, while the complete set of figures and tables is provided in the Supplementary Material, together with the complete analysis of computational performance.\ech\
In the first study, all methods are evaluated at constant thresholds. We set $u=c\,\mathbf 1_m$, with $c$ taking eleven equally spaced values in $[-2,2]$, while varying $m$, $\nu$, and the matrix type. Figure~\ref{fig:compact_constant_main_log} summarizes the resulting relative errors on the log-probability scale.
The first two rows of Figure~\ref{fig:compact_constant_main_log} focus on Type~A dependence and report the results for $\rho=0.50$, revealing a clear and consistent pattern. Both EP methods tend to underestimate the probability. As already observed by \citet{fasano2025multivariate}, constant-correlation matrices represent a particularly challenging setting for EP-based methods. More specifically, for the Gaussian-Gamma EP, the bias is smallest around the origin, where the target probability coincides with the corresponding Gaussian probability, and increases in both directions, particularly for large positive thresholds. For the structured Gaussian EP, instead, the bias is smallest in the left tail and increases more moderately as $c$ grows. \augu In the left tail, the large denominator $|\log p_0|$ in $\delta_{\log}$ makes the underestimation by Gaussian-Gamma EP less apparent than on the original probability scale (see Supplementary Section~S3.1)\ech. At the origin, MET, SOV, and TLR are very accurate, whereas both EP methods show a small negative bias. As the target probabilities become smaller and $c$ approaches $-2$, SOV and TLR also begin to exhibit some bias, which becomes more pronounced as the dimension increases. Results for $\rho=0.25$ and $\rho=0.75$ are reported in the Supplementary Material.

The third and fourth rows of Figure~\ref{fig:compact_constant_main_log} depict the results for Type B matrices. The strengths of the EP-based methods are particularly evident in this setting. For nearly all values of the threshold $c$, both algorithms closely match the MET estimates and require only a fraction of the running time of MET (see Supplementary Section~S3.3).
By contrast, although SOV has a running time comparable to that of structured Gaussian EP at $m=512$, it severely underestimates the probability for low thresholds in dimensions $m\ge256$.
In particular, for low values of $c$, as both the degrees of freedom and the dimension increase, the method occasionally underflows, which explains the missing boxplots on the left side of {some of the panels with $m\ge256$, such as the one for Type~B, $\nu=20$, $m=512$ (fourth row, right column)}. The results for {Type C}, reported in the bottom two rows of Figure~\ref{fig:compact_constant_main_log}, present a very similar pattern for $m\le256$, with both EP approximations remaining close to MET. \augu For $m=512$ the pattern is the same on the log scale, whereas, for this matrix, MET has a large Monte Carlo variability on the probability scale (see the Supplementary Material), so that the differences between the EP methods and MET on that scale are of the order of the variability of MET itself. \ech

\begin{figure}[!tp]
	\centering
	\includegraphics[width=\linewidth]{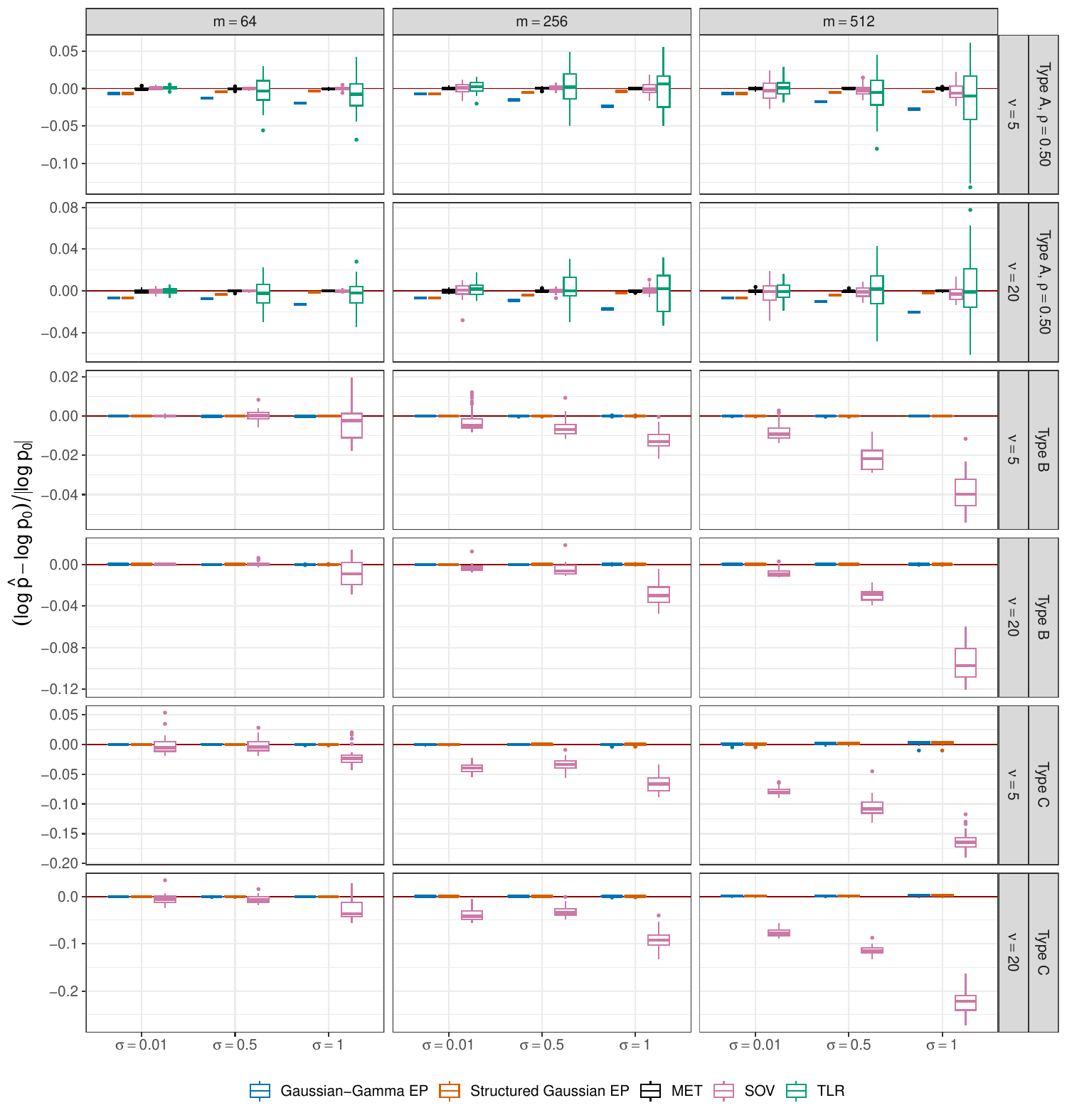}
	\caption{Random-threshold scenario. Boxplots of the relative errors on the log-probability scale across 30 runs based on the same realization of $z$, stratified by method, degrees of freedom, dimension, and correlation structure. Rows correspond to matrix type and degrees of freedom, while columns correspond to the dimension $m$. For Type~A, only $\rho=0.50$ is shown. The reference $p_0$ is obtained by adaptive quadrature for Type~A and is the MET estimate for Types~B and~C. The horizontal axis reports $\sigma\in\{0.01,0.5,1\}$. Negative values indicate underestimation. TLR is reported only for Type~A.}
	\label{fig:compact_random_main_log}
\end{figure}

\augu 
In the second experiment, the thresholds are random and heterogeneous: $u=\sigma z$, with $z\sim\Nor_m(0,I_m)$ and $\sigma\in\{0.01,0.5,1\}$, so that each coordinate has a different threshold centered at zero, with dispersion controlled by $\sigma$. The vector $z$ is kept fixed across methods and matrix types for each dimension. The results, reported in Figure~\ref{fig:compact_random_main_log}, largely mirror those observed in the constant-threshold experiment.
For Type~A, the structured Gaussian EP remains accurate across all values of $\sigma$, with a bias that increases with the correlation level. By contrast, the Gaussian-Gamma EP becomes less accurate as $\sigma$ increases, i.e., as the thresholds move farther from the origin. MET, SOV, and TLR are accurate for $\rho=0.50$, whereas for $\rho=0.25$, SOV and TLR show noticeable bias at the largest dimension (see the Supplementary Material). For Types~B and~C, both EP methods remain close to MET. As in the constant-threshold experiment, for Type~C with $m=512$, discrepancies from MET on the probability scale are comparable to the Monte Carlo variability of MET itself.

The third simulation study is designed to assess the numerical stability of the proposed implementations. Specifically, we recompute all probabilities from the first, constant-threshold scenario while varying $\varepsilon_{\mathrm{frac}}$, and consider only the two EP methods for each value $\varepsilon_{\mathrm{frac}}\in\{0.01,0.25,0.5,0.75,0.99\}$. We then compute, for each alternative value of $\varepsilon_{\mathrm{frac}}$, the maximum absolute difference between the resulting log-probability estimates and those obtained under the default choice $\varepsilon_{\mathrm{frac}}=0.5$.
For each EP method and matrix type, the maximum reported in Supplementary Table~S2 is taken over all dimensions, thresholds, degrees of freedom and replicates, as well as over all correlation levels for Type~A.
All discrepancies are negligible, indicating that the choice of $\varepsilon_{\mathrm{frac}}$ has no practical impact on the resulting estimates.

The fourth and final study examines the behavior of the proposed EP methods at the origin, $u= 0$, using the same correlation matrices and degrees of freedom as in the previous experiments.
As discussed in Section~\ref{sec:structured_w_update}, at the origin the multivariate Student-$t$ probability coincides with the corresponding Gaussian probability for every $\nu>0$.
Since all $\kappa_i$ vanish, the likelihood factors depend only on $\beta$.
In Gaussian-Gamma EP, the hybrid marginal of $\lambda$ therefore coincides with its cavity marginal at each site update, so that $\rho_i$ and $\zeta_i$ remain zero for all $i$.
In structured Gaussian EP, the $w$-site remains fixed at its initial value.
Both methods therefore recover, up to numerical precision, the Gaussian probit EP updates of~\citet{fasano2025multivariate}.
As a numerical check on our implementations, we compare the log-probabilities estimated by each proposed method with those obtained using the Gaussian EP algorithm of~\citet{fasano2025multivariate}.
For each EP method and each combination of matrix type, $m$ and $\nu$, Supplementary Table~S3 reports the maximum absolute difference over matrices of that type, values of $\varepsilon_{\mathrm{frac}}$ and replicates.
As expected, the discrepancies are negligible in all settings and show no systematic dependence on $\nu$.
\ech
Overall, the experiments highlight a clear distinction between the two dependence regimes considered. For constant-correlation matrices, the structured Gaussian EP is more reliable than the Gaussian-Gamma EP, being generally more accurate across all the settings considered while also requiring less computational time; at the largest dimension, its running time is comparable to that of SOV and TLR (see the Supplementary Material). \augu For Types~B and~C, the two EP methods show similar agreement with MET, while structured Gaussian EP is faster\ech. Taken together, these results support the EP approximations as computationally attractive complements to existing sampling-based methods, particularly in high dimensions and in low-probability regimes, where SOV and TLR may lose accuracy. Their main limitation emerges under strongly correlated constant-correlation structures, where a non-negligible negative bias can remain.

\section{Discussion}
\label{sec:discussion}

\augu
In this paper, we showed that the lower-orthant probability of a multivariate Student-$t$ distribution can be expressed as the marginal likelihood of a hierarchical Bayesian probit model.
We obtained this representation by combining the Gaussian--probit duality of \citet{fasano2025multivariate} with the Gaussian--Gamma scale-mixture representation of the Student-$t$ distribution.
This reformulation makes the problem amenable to EP, because the likelihood factorizes into one-dimensional probit terms while the dependence structure is encoded through the Gaussian coefficient vector and the common scale variable.
We exploited this structure to develop two deterministic EP approximations to the marginal likelihood.\ech\
Gaussian-Gamma EP retains the Gaussian-Gamma scale-mixture structure of the dual representation, yielding a Gaussian approximation for~$\beta$ and a Gamma approximation for $\lambda$.
Its calculations have a tractable analytic structure: the hybrid normalizers reduce to univariate noncentral-$t$ cdf evaluations, the projected $z_i$-moments can be obtained from derivatives of these normalizers, and the scale moments follow from Gamma shape-shift identities.
The main limitation is that the resulting global approximation factorizes between $\beta$ and $\lambda$, thereby neglecting their posterior dependence.
Structured Gaussian EP addresses this limitation by working with $w=\sqrt{\lambda}$ and using a full Gaussian approximation over $(\beta^\top,w)^\top$.
This allows the approximation to represent posterior dependence between the Gaussian component and the transformed scale.
In this case, the likelihood-site updates are available in closed form through ESN identities, and the only remaining nonstandard calculation is the scalar update associated with the $q_w(w)$ factor, which is performed using deterministic one-dimensional quadrature.
The price paid is that the marginal approximation for the scale is no longer Gamma and it does not enforce the exact positive support of $w$.
The two approximations should therefore be regarded as complementary:
Gaussian-Gamma EP is attractive when preserving the marginal scale-mixture structure is important and noncentral-$t$ evaluations are stable, while structured Gaussian EP is attractive when posterior dependence between the Gaussian component and the scale is expected to dominate the approximation error.

\appendix

\section{Proofs for Gaussian-Gamma EP}
\label{app:gg_proofs}

\subsection{Proof of Proposition~\ref{prop:gg_global_normalizer}}
\label{app:proof_gg_global_normalizer}
By definition, $Z_q^{\textsc{gg}} = Z_q^{(\beta)} Z_q^{(\lambda)}$, or, equivalently, $\log Z_q^{\textsc{gg}} = \log Z_q^{(\beta)} + \log Z_q^{(\lambda)}$,
where
\begin{equation*}
  Z_q^{(\beta)} = \int p(\beta) \prod_{i=1}^m \tilde f_i^{(\beta)}(\beta)\, d\beta,
  \qquad
  Z_q^{(\lambda)} = \int p(\lambda) \prod_{i=1}^m \tilde f_i^{(\lambda)}(\lambda)\, d\lambda.
\end{equation*}

For the Gamma part, \eqref{eq:ep:kernel:gamma} implies 
\begin{equation*}
    \begin{split}
        Z_q^{(\lambda)}
        = \dfrac{\Gamma(a)}{\Gamma\left(\frac{\nu}{2}\right)}
        \left(\frac{\nu}{2}\right)^{\frac{\nu}{2}}
        \frac{1}{b^a},
    \end{split}
\end{equation*}
or, equivalently,
\begin{equation*}
\log Z_q^{(\lambda)}
  = \frac{\nu}{2}\log\left(\frac{\nu}{2}\right) - \log\Gamma\left(\frac{\nu}{2}\right) + \log\Gamma(a) - a\log b.
\end{equation*}

As for the Gaussian part, it follows from \eqref{eq:ep:kernel:gauss} that
\begin{equation}
    \begin{split}
    Z_q^{(\beta)}
    & = |\Omega|^{-1/2} (2\pi)^{-m/2} \int \exp\left\{- \frac{1}{2}\beta^\top Q\beta + \beta^\top r\right\} d\beta\\
    &= |\Omega|^{-1/2}|Q|^{-1/2}
    \exp\!\left\{\frac{1}{2} r^\top Q^{-1} r\right\},
    \end{split}
\end{equation}
where we have exploited the standard identity 
$$
\int 
\exp\left\{
- \frac{1}{2}\beta^\top Q\beta + \beta^\top r
\right\}
d\beta
=
(2\pi)^{m/2} |Q|^{-1/2}
\exp\!\left\{\frac{1}{2} r^\top Q^{-1} r\right\}.
$$

By recalling that $\Gamma = Q^{-1}$ and $\mu = \Gamma r$ this implies
\begin{equation*}
   \log Z_q^{(\beta)}
  = -\frac{1}{2}\log|\Omega| - \frac{1}{2}\log|Q| + \frac{1}{2}r^\top Q^{-1}r
  = -\frac{1}{2}\log|\Omega| + \frac{1}{2}\log|\Gamma| + \frac{1}{2}r^\top\mu.   
\end{equation*}
Summing $\log Z_q^{(\beta)}$ and $\log Z_q^{(\lambda)}$ concludes the proof of Proposition~\ref{prop:gg_global_normalizer}.

\subsection{Proof of Proposition~\ref{prop:gg_site_update}}
\label{app:proof_gg_site_update}
For the projected Gaussian component, combining the cavity kernel with the updated
site gives
\[
q_{\textsc{ep-gg}}^\new(z_i) \propto \tilde f_i^{(z_i),\new}(z_i)\, q_{-i}(z_i)
        \propto \exp\left\{-\frac{1}{2}(\tau_{-i}+\tau_i^\new)z_i^2 + (\eta_{-i}+\eta_i^\new) z_i\right\},
\]
which is the kernel of a Gaussian density with natural parameters $\eta_{-i}+\eta_i^\new$ and $\tau_{-i}+\tau_i^\new$.
Matching its mean and variance to $\widetilde\mu_i^{(z_i)}$ and $\widetilde v_i^{(z_i)}$ gives $\tau_{-i}+\tau_i^{\new}=1/\widetilde v_i^{(z_i)}$ and
$\eta_{-i}+\eta_i^{\new}=\widetilde\mu_i^{(z_i)}/\widetilde v_i^{(z_i)}$, which proves \eqref{eq:site_update_z}.

Similarly, the Gamma component satisfies
\[
q_{\textsc{ep-gg}}^\new(\lambda) \propto \tilde f_i^{(\lambda),\new}(\lambda)\, q_{-i}(\lambda)
        \propto \lambda^{a_{-i}+\rho_i^\new-1} \exp\left\{-(b_{-i}+\zeta_i^\new)\lambda\right\},
\]
which is the kernel of a Gamma distribution with shape and rate parameters $a_{-i}+\rho_i^\new=\E_{q_{\textsc{ep-gg}}^\new}\big(\lambda\big)^2/\Var_{q_{\textsc{ep-gg}}^\new}\big(\lambda\big)$ and $b_{-i}+\zeta_i^\new=\E_{q_{\textsc{ep-gg}}^\new}\big(\lambda\big)/\Var_{q_{\textsc{ep-gg}}^\new}\big(\lambda\big)$.
Matching the mean and variance of this Gamma kernel to
$\widetilde\mu_i^{(\lambda)}$ and $\widetilde v_i^{(\lambda)}$ gives
$a_{-i}+\rho_i^{\new}=(\widetilde\mu_i^{(\lambda)})^2/\widetilde v_i^{(\lambda)}$ and
$b_{-i}+\zeta_i^{\new}=\widetilde\mu_i^{(\lambda)}/\widetilde v_i^{(\lambda)}$, which proves
\eqref{eq:site_update_lam}.

Finally, the updated site constant $Z_i^{\new}$ is determined by the zeroth-order moment matching condition, which enforces
\[
\iint q_{-i}(z_i,\lambda)q_i^{\new}(z_i,\lambda)\,dz_i\,d\lambda
=
\widetilde Z_i.
\]
Calling $\bar Z_i^{\new}=\iint q_{-i}(z_i,\lambda)\, \tilde f_i^{(z_i),\new}(z_i)\, \tilde f_i^{(\lambda),\new}(\lambda)\, dz_i\,d\lambda$, one has
\begin{equation}
\begin{split}
    \iint q_{-i}(z_i,\lambda)q_i^{\new}(z_i,\lambda)\,dz_i\,d\lambda
    = \frac{\bar Z_i^{\new}}{Z_i^{\new}},
\end{split}
\end{equation}
so that
\begin{equation}
\label{eq:Zi_update}
    Z_i^{\new} = \frac{\bar Z_i^{\new}}{\widetilde Z_i}.
\end{equation}
To conclude, it remains to discuss how to obtain $\bar Z_i^{\new}$.
This is the local analogue of $Z_q^{\textsc{gg}}$: while $Z_q^{\textsc{gg}}$ is the normalizing constant of the global EP kernel, $\bar Z_i^{\new}$ is the normalizing constant of the kernel obtained by combining the cavity with the updated site kernels.
Adapting the argument used for $Z_q^{\textsc{gg}}$, $\bar Z_i^{\new}$ factorizes as
\begin{equation}
  \label{eq:barZi_factorization}
  \bar Z_i^{\new}
  =
  \bar Z_{i,z_i}^{\new}\,
  \bar Z_{i,\lambda}^{\new},
\end{equation}
with
\[
  \bar Z_{i,z_i}^{\new}
  =
  \int
  \tilde f_i^{(z_i),\new}(z_i)\,
  \phi(z_i;m_{-i},s_{-i}^2)\,dz_i,
  \qquad
  \bar Z_{i,\lambda}^{\new}
  =
  \int
  \tilde f_i^{(\lambda),\new}(\lambda)\,
  \Ga(\lambda;a_{-i},b_{-i})\,d\lambda.
\]

For the Gaussian part, writing the cavity as a function of the natural parameters $\tau_{-i} = 1/s_{-i}^2$ and $\eta_{-i} = m_{-i}/{s_{-i}^2}$, one has
\begin{equation}
\label{eq:barZi_zeta}
\begin{split}
    \bar Z_{i,z_i}^{\new}
  &=
  \dfrac{1}{\Psi(\eta_{-i},\,\tau_{-i})}
  \int
  \exp\!\left\{\eta_i^{\new} z_i - \frac{1}{2}\tau_i^{\new} z_i^2\right\}
  \exp\!\left\{\eta_{-i} z_i - \frac{1}{2}\tau_{-i} z_i^2\right\}\,dz_i\\
  &=
  \frac{\Psi(\eta_{-i}+\eta_i^{\new},\,\tau_{-i}+\tau_i^{\new})}
       {\Psi(\eta_{-i},\,\tau_{-i})},
\end{split}
\end{equation}
where $\Psi(\eta,\tau)$ is defined as in Proposition ~\ref{prop:gg_site_update}.

For the Gamma part, one gets
\begin{equation}
\label{eq:barZi_lambda}
\begin{split}
    \bar Z_{i,\lambda}^{\new}
  &=
  \int
  \lambda^{\rho_i^{\new}} e^{-\zeta_i^{\new}\lambda}
  \Ga(\lambda;a_{-i},b_{-i})\,d\lambda  \\
  &=
  \frac{b_{-i}^{a_{-i}}}{\Gamma(a_{-i})}
  \frac{\Gamma(a_{-i}+\rho_i^{\new})}
       {(b_{-i}+\zeta_i^{\new})^{a_{-i}+\rho_i^{\new}}}.
\end{split}
\end{equation}

Substituting \eqref{eq:barZi_factorization}, \eqref{eq:barZi_zeta}, and
\eqref{eq:barZi_lambda} into \eqref{eq:Zi_update} gives the explicit update
\begin{equation}
  \label{eq:logZi_update}
  \log Z_i^{\new}
  =
  \log \bar Z_{i,z_i}^{\new}
  +
  \log \bar Z_{i,\lambda}^{\new}
  -
  \log \widetilde Z_i,
\end{equation}
which proves \eqref{eq:logZi_update_explicit}.
Note that all terms on the right-hand side are functions of quantities already available at the
current EP update: the cavity parameters, the updated site natural parameters, and the
hybrid normalizer $\widetilde Z_i$.

\subsection{Proof of Proposition~\ref{prop:tilted_normalizer}}
\label{app:proof_tilted_normalizer}
Starting from \eqref{eq:tilted_normalizer_start}, integrate first with respect to $z_i$.
Since $z_i\sim \Nor(m_{-i},s_{-i}^2)$ under the EP cavity distribution, adapting Lemma 7.1 in \citet{AzzaliniCapitanio2013}, one has
\begin{equation}
\label{eq:probit_gaussian_conv}
\E_{z_i\sim \Nor(m_{-i},s_{-i}^2)}\!\left(
\Phi\!\bigl(z_i+\kappa_i\sqrt{\lambda}\bigr)
\right)
=
\Phi\!\left(
\frac{m_{-i}+\kappa_i\sqrt{\lambda}}{\sqrt{1+s_{-i}^2}}
\right).
\end{equation}
Hence
\begin{equation}
\widetilde Z_i
=
\int_0^\infty
\Phi\!\left(
\frac{m_{-i}+\kappa_i\sqrt{\lambda}}{\sqrt{1+s_{-i}^2}}
\right)
\Ga(\lambda;a_{-i},b_{-i})\,d\lambda.
\label{eq:tilted_normalizer_after_z}
\end{equation}

Equation~\eqref{eq:tilted_normalizer_nct} now follows from the Gamma integral identity in \citet{AzzaliniCapitanio2003}.
For completeness, we provide the derivation below.
Let $Y \sim \Nor(0,1)$ be independent of $\lambda$. By rewriting probabilities as expectations of indicator functions and applying the tower property of expectation, we can write \eqref{eq:tilted_normalizer_after_z} as
\begin{equation*}
\widetilde Z_i
=
\Pr\!\left(
Y\le \frac{m_{-i}+\kappa_i\sqrt{\lambda}}{\sqrt{1+s_{-i}^2}}
\right).   
\end{equation*}

By properties of Gamma distributions and their relationships with the chi-squared distribution, we can write $\lambda= K/(2b_{-i})$, with $K\sim \chi^2_{2a_{-i}}$, so that the above becomes
\begin{equation}
    \begin{split}
        \widetilde Z_i
        =
        \Pr\!\left(
        \frac{Y - m_{-i}/\sqrt{1+s_{-i}^2}}{\sqrt{K/(2a_{-i})}}
        \le \frac{\kappa_i}{\sqrt{1+s_{-i}^2}}
        \sqrt{\frac{a_{-i}}{b_{-i}}}
        \right).
    \end{split}
\end{equation}
Equation \eqref{eq:tilted_normalizer_nct} follows by noticing that the left-hand side term in the probability is a noncentral-$t$ random variable with $2a_{-i}$ degrees of freedom and noncentrality parameter $-m_{-i}/\sqrt{1+s_{-i}^2}$.

\subsection{Proof of Corollary~\ref{cor:hybrid_marginal}}
\label{app:proof_hybrid_marginal}
Starting from~\eqref{eq:weight_def_sec5},
\[
w_i(z_i)
=
\int_0^\infty
\Phi(z_i+\kappa_i\sqrt\lambda)\,
\Ga(\lambda;a_{-i},b_{-i})\,d\lambda.
\]
This is the same calculation as in the proof of Proposition~\ref{prop:tilted_normalizer}, but without Gaussian averaging over $z_i$. Indeed, the integral above is obtained by setting $m_{-i}=z_i$ and $s_{-i}^2=0$ on the right-hand side of~\eqref{eq:tilted_normalizer_after_z}.
This gives~\eqref{eq:weight_closed_form_sec5}, and \eqref{eq:tilted_z_nct_form} follows by substitution into~\eqref{eq:tilted_z_weight_form}.

\subsection{Proof of Proposition~\ref{prop:z_moments}}
\label{app:proof_z_moments}
Taking the first derivative of $\psi_i(\xi)=\log G_i(\xi, a_{-i})$
one gets
\[
\psi_i'(\xi)
=
\frac{\partial_\xi G_i(\xi,a_{-i})}{G_i(\xi,a_{-i})},
\]
where $\partial_\xi$ denotes the partial derivative with respect to $\xi$, and, recalling Proposition \ref{prop:tilted_normalizer}
\begin{equation}
G_i(\xi, a_{-i})
=\iint
\Phi\!\bigl(z_i+\kappa_i\sqrt{\lambda}\bigr)\,
\phi(z_i;\xi,s_{-i}^2)\,
\Ga(\lambda;a_{-i},b_{-i})\,
dz_i\,d\lambda.
\end{equation}
Differentiating under the integral sign and using 
\[
\partial_\xi \phi(z;\xi,s^2)=\frac{z-\xi}{s^2}\, \phi(z;\xi,s^2),
\]
we have
\[
\partial_\xi G_i(\xi,a_{-i})
=
\iint
\Phi\!\bigl(z_i+\kappa_i\sqrt{\lambda}\bigr)\,
\phi(z_i;\xi,s_{-i}^2)\,
\Ga(\lambda;a_{-i},b_{-i})\,
\frac{z_i-\xi}{s_{-i}^2}
\,dz_i\,d\lambda.
\]
Thus, from the form of the hybrid density \eqref{eq:tilted_z_lambda} and the fact that $G_i(m_{-i},a_{-i})=\widetilde Z_i$, it holds
\begin{equation}
    \label{eq:psiprime_in_cavity}
    \psi_i'(m_{-i})
    =
    \frac{\partial_\xi G_i(m_{-i},a_{-i})}{G_i(m_{-i},a_{-i})}
    =
    \frac{\tilde\mu_i^{(z_i)}-m_{-i}}{s_{-i}^2},
\end{equation}
so that
$\tilde\mu_i^{(z_i)}
=
m_{-i}+s_{-i}^2\,\psi_i'(m_{-i})$.

Differentiating once more,
\begin{equation}
    \label{eq:psiprimeprime}
    \psi_i''(\xi)
    =
    \frac{\partial^2_\xi G_i(\xi,a_{-i})}{G_i(\xi,a_{-i})}
    -
    \left(\frac{\partial_\xi G_i(\xi,a_{-i})}{G_i(\xi,a_{-i})}\right)^2
    =
    \frac{\partial^2_\xi G_i(\xi,a_{-i})}{G_i(\xi,a_{-i})}
    - \left(\psi_i'(\xi) \right)^2.
\end{equation}
A direct calculation gives
\begin{equation*}
\begin{split}
    \partial^2_\xi G_i(\xi,a_{-i})
    &=
    \iint
    \partial_\xi
    \left[
    \left(\frac{z_i-\xi}{s_{-i}^2}\right)
    \,\phi(z_i;\xi,s_{-i}^2)
    \right]
    \Phi\!\bigl(z_i+\kappa_i\sqrt{\lambda}\bigr)\,
    \Ga(\lambda;a_{-i},b_{-i})\,
    dz_i\,d\lambda\\
    &=
    \iint
    \left[
    \left(\frac{z_i-\xi}{s_{-i}^2}\right)^2 - \frac{1}{s_{-i}^2}
    \right]
    \,\phi(z_i;\xi,s_{-i}^2)
    \,\Phi\!\bigl(z_i+\kappa_i\sqrt{\lambda}\bigr)\,
    \Ga(\lambda;a_{-i},b_{-i})\,
    dz_i\,d\lambda,
\end{split}
\end{equation*}
so that
\[
\partial^2_\xi G_i(m_{-i},a_{-i}) = G_i(m_{-i},a_{-i})\, \E_{h_i}\left[
    \left(\frac{z_i-m_{-i}}{s_{-i}^2}\right)^2 - \frac{1}{s_{-i}^2}
    \right].
\]
Now, exploiting the identity
\[
\E_{h_i}\left[\left(z_i-m_{-i}\right)^2\right]
    = \tilde v_i^{(z_i)} + \left(\tilde\mu_i^{(z_i)}-m_{-i}\right)^2
\]
one obtains
\begin{equation}
    \label{eq:Zprimeprime_ratio_incavity}
    \frac{\partial^2_\xi G_i(m_{-i},a_{-i})}{G_i(m_{-i},a_{-i})}
    =
    \frac{\tilde v_i^{(z_i)}+\bigl(\tilde\mu_i^{(z_i)}-m_{-i}\bigr)^2-s_{-i}^2}{(s_{-i}^2)^2}.
\end{equation}
Thus, combining \eqref{eq:psiprimeprime} with \eqref{eq:Zprimeprime_ratio_incavity} and \eqref{eq:psiprime_in_cavity}, it follows
\[
\psi_i''(m_{-i})
=
\frac{\tilde v_i^{(z_i)}-s_{-i}^2}{(s_{-i}^2)^2},
\]
and therefore
$\tilde v_i^{(z_i)}
=
s_{-i}^2
+
(s_{-i}^2)^2\,\psi_i''(m_{-i})$.

\subsection{Proof of Proposition~\ref{prop:lambda_moments}}
\label{app:proof_lambda_moments}
One has
\begin{equation*}
\begin{split}
    \E_{h_i}(\lambda^r)
    &=
    \frac{1}{G_i(m_{-i},\,a_{-i})} \iint \lambda^r\, \Phi\!\bigl(z_i+\kappa_i\sqrt{\lambda}\bigr)\,
    \phi(z_i;m_{-i},s_{-i}^2)\,
    \Ga(\lambda;a_{-i},b_{-i})\,dz_i\,d\lambda\\
    &= \frac{1}{G_i(m_{-i},\,a_{-i})} 
    \, \frac{\Gamma(a_{-i}+r)}{\Gamma(a_{-i})}\, b_{-i}^{-r}\, 
    \iint \Phi\!\bigl(z_i+\kappa_i\sqrt{\lambda}\bigr)\,
    \phi(z_i;m_{-i},s_{-i}^2)\,
    \Ga(\lambda;a_{-i}+r,b_{-i})\,dz_i\,d\lambda\\
    &=
    \frac{\Gamma(a_{-i}+r)}{\Gamma(a_{-i})}\, b_{-i}^{-r}\,
    \frac{G_i(m_{-i},\,a_{-i}+r)}{G_i(m_{-i},\,a_{-i})}
\end{split}
\end{equation*}
where the second equality follows from the identity
\[
\lambda^r \Ga(\lambda;\alpha,\beta)
=
\frac{\Gamma(\alpha+r)}{\Gamma(\alpha)}\,
\beta^{-r}\,
\Ga(\lambda;\alpha+r,\beta),
\]
while the third follows from Proposition \ref{prop:tilted_normalizer} with $a_{-i}$ replaced by $a_{-i}+r$, which by \eqref{eq:Gi_def} gives $G_i(m_{-i}, a_{-i}+r)$.

\section{Proofs for structured Gaussian EP}
\label{app:structured_proofs}

\subsection{Proof of Proposition~\ref{prop:sg_global_normalizer}}
\label{app:proof_sg_global_normalizer}

By definition 
$Z_q^{\textsc{sg}}
=
\int_{\mathbb R^{m+1}}
\phi_m(\beta;0,\Omega)\,
\widetilde f_w(w)
\prod_{i=1}^m \widetilde f_i(\theta)
\,d\theta$.
The result is obtained by adapting the derivation of $Z_q^{(\beta)}$ in Appendix \ref{app:proof_gg_global_normalizer}.
Following the notation of Section~\ref{sec:structured_family}, the integrand can be written as
\[
(2\pi)^{-m/2}|\Omega|^{-1/2}
\exp\left\{
-\frac12\theta^\top V^{-1}\theta+r^\top\theta
\right\},
\]
where
\[
V^{-1}=P_\beta+\tau_w e_we_w^\top+\sum_{i=1}^m\tau_i a_i a_i^\top,
\qquad
r=\eta_w e_w+\sum_{i=1}^m\eta_i a_i,
\qquad
P_\beta=
\begin{pmatrix}
\Omega^{-1} & 0\\
0 & 0
\end{pmatrix}.
\]
Therefore,
\[
Z_q^{\textsc{sg}}
=
(2\pi)^{-m/2}|\Omega|^{-1/2}
\int_{\mathbb R^{m+1}}
\exp\left\{
-\frac12\theta^\top V^{-1}\theta+r^\top\theta
\right\}
d\theta .
\]
Since
\[
\int_{\mathbb R^{m+1}}
\exp\left\{
-\frac12\theta^\top V^{-1}\theta+r^\top\theta
\right\}
d\theta
=
(2\pi)^{(m+1)/2}|V|^{1/2}
\exp\left\{\frac12 r^\top V r\right\},
\]
and $\mu_\theta=Vr$, this yields
\[
Z_q^{\textsc{sg}}
=
(2\pi)^{1/2}|\Omega|^{-1/2}|V|^{1/2}
\exp\left\{\frac12 r^\top \mu_\theta\right\}.
\]
Taking logarithms proves
\[
\log Z_q^{\textsc{sg}}
=
\frac12\log(2\pi)
-
\frac12\log|\Omega|
+
\frac12\log|V|
+
\frac12 r^\top \mu_\theta .
\]

\subsection{Proof of Proposition~\ref{prop:structured_likelihood_moments}}
\label{app:proof_structured_likelihood}
If $Y$ has an ESN distribution with parameters
$(\xi,\omega^2,\alpha,\tau)$ in the notation of
\citet[][Sec.~2.2]{AzzaliniCapitanio2013}, its density is
\[
  f_Y(y)
  =
  \frac{1}{\omega}\,
  \phi\!\left(\frac{y-\xi}{\omega}\right)
  \frac{
  \Phi\!\left\{
      \tau\sqrt{1+\alpha^2}
      +
      \alpha\frac{y-\xi}{\omega}
  \right\}
  }{\Phi(\tau)}.
\]
We now compare this expression with the hybrid density
\[
  h_i(z_i)
  =
  \frac{1}{\widetilde Z_i}
  \Phi(z_i)\,\phi(z_i;m_{-i},s_{-i}^2).
\]
Setting
\[
  \xi=m_{-i},
  \qquad
  \omega^2=s_{-i}^2,
  \qquad
  \alpha=s_{-i},
  \qquad
  \tau=c_i=\frac{m_{-i}}{\sqrt{1+s_{-i}^2}},
\]
as in Proposition~\ref{prop:structured_likelihood_moments}, gives
\[
  \tau\sqrt{1+\alpha^2}
  +
  \alpha\frac{z_i-\xi}{\omega}
  =
  \frac{m_{-i}}{\sqrt{1+s_{-i}^2}}\sqrt{1+s_{-i}^2}
  +
  s_{-i}\frac{z_i-m_{-i}}{s_{-i}}
  =
  z_i.
\]
Therefore, for such a choice of the parameters, the density writes
\[
  f_Y(y)
  =
  \phi(y;m_{-i},s_{-i}^2)
  \frac{\Phi(y)}{\Phi(c_i)}.
\]
Comparing this expression with the hybrid \eqref{eq:structured_likelihood_hybrid} shows that the latter is an ESN density with parameters as above and normalizing constant $\widetilde Z_i=\Phi(c_i)$.

The first two moments follow from \citet[][Eqs.~(2.44)--(2.45)]{AzzaliniCapitanio2013}, where it is shown that if $Y\sim \mathrm{ESN}(\xi,\omega^2,\alpha,\tau)$, then
\[
  \E(Y)=\xi+\zeta_1(\tau)\omega\delta,
  \qquad
  \Var(Y)=\omega^2\{1+\zeta_2(\tau)\delta^2\},
\]
where
\[
  \delta=\frac{\alpha}{\sqrt{1+\alpha^2}},
  \qquad
  \zeta_1(t)=\frac{\phi(t)}{\Phi(t)},
  \qquad
  \zeta_2(t)=-\zeta_1(t)\{t+\zeta_1(t)\}.
\]
In the present case,
\[
  \delta=\frac{s_{-i}}{\sqrt{1+s_{-i}^2}},
  \qquad
  \zeta_1(c_i)=R_i.
\]
Hence
\[
  \widetilde\mu_i^{(z_i)}
  =
  m_{-i}
  +
  s_{-i}\frac{s_{-i}}{\sqrt{1+s_{-i}^2}}R_i
  =
  m_{-i}
  +
  \frac{s_{-i}^2}{\sqrt{1+s_{-i}^2}}R_i,
\]
and, using
\(\zeta_2(c_i)=-R_i(c_i+R_i)\),
\[
\begin{aligned}
  \widetilde v_i^{(z_i)}
  &=
  s_{-i}^2
  \left[
  1
  -
  R_i(c_i+R_i)
  \frac{s_{-i}^2}{1+s_{-i}^2}
  \right]
  =
  s_{-i}^2
  -
  \frac{s_{-i}^4}{1+s_{-i}^2}R_i(c_i+R_i),
\end{aligned}
\]
concluding the proof.

\bibliographystyle{cas-model2-names}
\bibliography{Biblio_restructured}

\clearpage

\setcounter{section}{0}
\renewcommand{\thesection}{S\arabic{section}}

\setcounter{equation}{0}
\renewcommand{\theequation}{S.\arabic{equation}}

\setcounter{figure}{0}
\renewcommand{\thefigure}{S\arabic{figure}}

\setcounter{table}{0}
\renewcommand{\thetable}{S\arabic{table}}

\begin{center}
{\LARGE\bfseries Supplementary Material\par}
\vspace{0.4em}
\end{center}

\section{Implementation details for Gaussian-Gamma EP}
\label{sec:algorithm}

\subsection{Global updates via Sherman--Morrison}
\label{sec:SM}

After moment matching at site $i$, the updated mean and covariance of the EP approximation can be computed efficiently using the Sherman-Morrison formula, as we now describe. Define the increments for the Gaussian site parameters as
\[
  \Delta\tau_i = \tau_i^{\mathrm{new}} - \tau_i,
  \qquad
  \Delta\eta_i = \eta_i^{\mathrm{new}} - \eta_i,
\]
and for the Gamma site parameters
\[
  \Delta\rho_i = \rho_i^{\mathrm{new}} - \rho_i,
  \qquad
  \Delta\zeta_i = \zeta_i^{\mathrm{new}} - \zeta_i.
\]
Recall from Section~\ref{sec:ep} that the global Gaussian precision and mean parameter are $Q = \Omega^{-1}+\sum_j \tau_j x_j x_j^\top$ and $r = \sum_j \eta_j x_j$, so that $\Gamma = Q^{-1}$ and $\mu = \Gamma r$.
After the update of site $i$, $Q$ and $r$ change to $Q + \Delta\tau_i x_i x_i^\top$ and $r + \Delta\eta_i x_i$ respectively.
Setting $v_i = \Gamma x_i$, $s_i^2 = x_i^\top v_i$, and $m_i = x_i^\top \mu$, the Sherman--Morrison formula applied to the rank-one update of $Q$ gives the updated covariance and mean:
\[
  \Gamma^{\mathrm{new}}
  = \Gamma - \frac{\Delta\tau_i}{1+\Delta\tau_i s_i^2} v_i v_i^\top,
\]
\[
  \mu^{\mathrm{new}}
  = \mu + v_i\left(\Delta\eta_i
  - \frac{\Delta\tau_i}{1+\Delta\tau_i s_i^2}(m_i + \Delta\eta_i s_i^2)\right).
\]
The log-determinant of $\Gamma$, needed for $\log Z_q^{\textsc{gg}}$, is updated via the matrix determinant lemma.
Since in practice all $\tau_i$ are usually initialized to zero, the starting value of $Q$ is equal to $\Omega^{-1}$, which is diagonal and computable in $\mathcal{O}(m)$ operations.
Each time $\tau_i$ is updated to $\tau_i^{\mathrm{new}}$, the rank-one Sherman--Morrison update of $\Gamma$ implies
\begin{equation}
  \label{eq:logdetGamma_update}
  \log|\Gamma^{\mathrm{new}}| = \log|\Gamma| - \log(1+\Delta\tau_i\,s_i^2),
\end{equation}
where $s_i^2 = x_i^\top\Gamma x_i$, with the scalar $1+\Delta\tau_i s_i^2$ already available.
This makes the $\log|\Gamma|$ update $\mathcal{O}(1)$ per site, avoiding any additional matrix factorization at the evidence step.
Finally, the global Gamma shape and rate parameters update as
\[
  a \leftarrow a + \Delta\rho_i,
  \qquad
  b \leftarrow b + \Delta\zeta_i.
\]
These follow directly from the definitions $a = \nu/2 + \sum_j \rho_j$ and $b = \nu/2 + \sum_j \zeta_j$.

\subsection{Pseudocode for Gaussian-Gamma EP}

Before presenting the pseudocode for the proposed Gaussian-Gamma EP algorithm, we briefly describe two important components: damping and convergence assessment.

\paragraph{Damping.}
To improve numerical stability, site updates are damped by a factor $\delta \in (0,1]$.
After computing the undamped updates $\tau_i^{\mathrm{new}}, \eta_i^{\mathrm{new}}, \rho_i^{\mathrm{new}}, \zeta_i^{\mathrm{new}}$ via \eqref{eq:site_update_z}--\eqref{eq:site_update_lam}, the actual site parameters are set to
\[
  \tau_i \leftarrow (1-\delta)\,\tau_i + \delta\,\tau_i^{\mathrm{new}}, \qquad
  \eta_i \leftarrow (1-\delta)\,\eta_i + \delta\,\eta_i^{\mathrm{new}},
\]
\[
  \rho_i \leftarrow (1-\delta)\,\rho_i + \delta\,\rho_i^{\mathrm{new}}, \qquad
  \zeta_i \leftarrow (1-\delta)\,\zeta_i + \delta\,\zeta_i^{\mathrm{new}}.
\]
The global parameters $(\Gamma, \mu, a, b)$ and the site constant $\log Z_i$ are then updated using the damped increments $\Delta\tau_i, \Delta\eta_i, \Delta\rho_i, \Delta\zeta_i$.
Setting $\delta = 1$ recovers standard (undamped) EP; smaller values of $\delta$ can stabilize convergence at the cost of requiring more sweeps.

\augu
\paragraph{Convergence.}
Each EP sweep consists of one update of all sites. To ensure that convergence reflects both stabilization of the approximation and successful updating of every site, we use three complementary criteria. Convergence is declared when:
\begin{itemize}
    \item[(i)] the largest scale-free change in the site parameters is below $\epsilon_{\mathrm{site}}=10^{-3}$;
    \item[(ii)] the absolute change in $\log\hat p$ between two successive sweeps is below $\epsilon_{\log p}=10^{-6}$;
    \item[(iii)] no site update is skipped during the last sweep.
\end{itemize}

The first criterion accounts for the different scales of the site parameters by standardizing each update with respect to the corresponding marginal or global scale. For site $i$, let $s_i^2$ denote the marginal variance of its linear predictor. To prevent small damping factors from leading to premature convergence, we monitor the undamped updates through
\[
\max\left\{
|\tau_i^{\mathrm{new}}-\tau_i|s_i^2,\;
|\eta_i^{\mathrm{new}}-\eta_i|s_i,\;
\frac{|\rho_i^{\mathrm{new}}-\rho_i|}{a},\;
\frac{|\zeta_i^{\mathrm{new}}-\zeta_i|}{b}
\right\},
\]
where $(\tau_i,\eta_i)$ are the Gaussian site parameters, $(\rho_i,\zeta_i)$ are the Gamma site parameters, and $a$ and $b$ denote the current global shape and rate of the Gamma approximation. Algorithm~\ref{alg:gaussian_gamma_ep} summarizes the resulting Gaussian-Gamma EP procedure.
\ech
\begin{algorithm}[h]
\caption{Pseudocode for Gaussian-Gamma EP}
\label{alg:gaussian_gamma_ep}
\begin{enumerate}
  \item \textbf{Pre-computation.}
    Set $\varepsilon^* = \varepsilon_{\mathrm{frac}}\,\lambda_{\min}(\Sigma)$ for a chosen fraction $\varepsilon_{\mathrm{frac}}\in(0,1)$ (e.g.\ $\varepsilon_{\mathrm{frac}}=1/2$);
    compute the lower triangular Cholesky factor $P = \operatorname{chol}(\Sigma - \varepsilon^* I_m)^\top$;
    set $x_i = P_{i\cdot}^\top$ for $i=1,\ldots,m$;
    set $\kappa_i = u_i/\sqrt{\varepsilon^*}$ for $i=1,\ldots,m$;
    set $\Omega = (1/\varepsilon^*) I_m$.

  \item \textbf{Initialization.}
    Set $\tau_i = \eta_i = \rho_i = \zeta_i = 0$ and $\log Z_i = 0$ for all $i = 1,\ldots,m$;
    $\Gamma = \Omega = (1/\varepsilon^*) I_m$;
    $\mu = 0$; $r = 0$;
    $\log|\Gamma| = m\log(1/\varepsilon^*)$;
    $a = \nu/2$;
    $b = \nu/2$.

  \item \textbf{Sweeps.} Repeat until convergence:
    \begin{enumerate}
      \item For $i = 1,\ldots,m$:
      \begin{enumerate}
        \item \textit{Current marginal.}
          Compute $v_i = \Gamma x_i$, $s_i^2 = x_i^\top v_i$, $m_i = x_i^\top \mu$.
        \item \textit{Gaussian cavity.}
          $\tau_{-i} = 1/s_i^2 - \tau_i$,\quad
          $\eta_{-i} = m_i/s_i^2 - \eta_i$,\quad
          $m_{-i} = \eta_{-i}/\tau_{-i}$,\quad
          $s_{-i}^2 = 1/\tau_{-i}$.
        \item \textit{Gamma cavity.}
          $a_{-i} = a - \rho_i$,\quad $b_{-i} = b - \zeta_i$.
        \item \textit{Hybrid normalizer.}
          Set $h=h_0\max\{1,|m_{-i}|,\sqrt{s_{-i}^2}\}$ for a small constant $h_0$ (e.g.\ $h_0 = 10^{-4}$).
          Evaluate via \eqref{eq:Gi_def}:
          \begin{itemize}
            \item $\log G_i(m_{-i},\,a_{-i})$,\; $\log G_i(m_{-i}\!+\!h,\,a_{-i})$,\; $\log G_i(m_{-i}\!-\!h,\,a_{-i})$\quad (for $z_i$-moments);
            \item $\log G_i(m_{-i},\,a_{-i}\!+\!1)$,\; $\log G_i(m_{-i},\,a_{-i}\!+\!2)$\quad (for $\lambda$-moments).
          \end{itemize}
          Note that $\log\widetilde Z_i = \log G_i(m_{-i},\,a_{-i})$.
        \item \textit{Hybrid moments of $z_i$.}
          Compute $\psi_i'(m_{-i})$ and $\psi_i''(m_{-i})$ via the finite differences presented in Section~\ref{sec:tilted}, using
          $\log G_i(m_{-i} \pm h, a_{-i})$, then obtain
          $\tilde\mu_i^{(z_i)} = \E_{h_i}\big(z_i\big)$ and $\tilde v_i^{(z_i)} = \Var_{h_i}(z_i)$
          via Proposition~\ref{prop:z_moments}.
        \item \textit{Hybrid moments of $\lambda$.}
          Compute $\tilde\mu_i^{(\lambda)} = \E_{h_i}\big(\lambda\big)$ and
          $\tilde v_i^{(\lambda)} = \Var_{h_i}(\lambda)$ via
          Proposition~\ref{prop:lambda_moments}, using
          $\log G_i(m_{-i}, a_{-i}+1)$ and $\log G_i(m_{-i}, a_{-i}+2)$.
        \item \textit{Undamped site updates.}
          Compute undamped $\tau_i^{\mathrm{new}},\eta_i^{\mathrm{new}}$ via
          \eqref{eq:site_update_z} and $\rho_i^{\mathrm{new}},\zeta_i^{\mathrm{new}}$
          via \eqref{eq:site_update_lam}.
        \item \textit{Damping.}
          Apply damping with factor $\delta$; record increments
          $\Delta\tau_i, \Delta\eta_i, \Delta\rho_i, \Delta\zeta_i$.
        \item \textit{Site constant.}
          Update $\log Z_i$ via \eqref{eq:logZi_update_explicit}, using the
          (damped) site parameters and $\log\widetilde Z_i = \log G_i(m_{-i},\,a_{-i})$.
        \item \textit{Global Gaussian update.}
            Update $\Gamma$ and $\mu$ via the Sherman--Morrison formulas in
            Section~\ref{sec:SM}, set $r\leftarrow r+\Delta\eta_i x_i$, and update $\log|\Gamma|\leftarrow \log|\Gamma|-\log(1+\Delta\tau_i s_i^2)$.
        \item \textit{Global Gamma update.}
          $a \leftarrow a + \Delta\rho_i$,\quad $b \leftarrow b + \Delta\zeta_i$.
      \end{enumerate}
    \end{enumerate}

  \item \textbf{Evidence.}
    Compute
    \[
      \log Z_q^{(\beta)}
      = -\frac{1}{2}\log|\Omega| + \frac{1}{2}\log|\Gamma| + \frac{1}{2}r^\top\mu,
    \]
    where $r = \sum_{i=1}^m \eta_i x_i$ and $\log|\Omega| = m\log(1/\varepsilon^*)$, and
    \[
      \log Z_q^{(\lambda)}
      = \frac{\nu}{2}\log\!\left(\frac{\nu}{2}\right)
        - \log\Gamma\!\left(\frac{\nu}{2}\right)
        + \log\Gamma(a) - a\log b.
    \]
    Set $\log Z_q^{\textsc{gg}}=\log Z_q^{(\beta)}+\log Z_q^{(\lambda)}$ and
    return
    \[
      \log \widehat{\rt}^{\textsc{gg}}_m(u;\Sigma,\nu) =
      \log Z_q^{\textsc{gg}}
      -\sum_{i=1}^m \log Z_i.
    \]
\end{enumerate}
\end{algorithm}

\augu
\subsection{Computational cost}
\label{sec:cost}

We analyze the computational cost for dense matrices in terms of the
dimension $m$ and the number $S$ of EP sweeps performed. Computational
costs are expressed in floating-point operations, treating scalar function
evaluations as having bounded cost with respect to $m$.

\paragraph{Preprocessing.}
Computing $\lambda_{\min}(\Sigma)$ by symmetric eigendecomposition and
the Cholesky factor of $\widetilde\Sigma=\Sigma-\varepsilon^*I_m$
each costs $\mathcal{O}(m^3)$.
Computing all $\kappa_i=u_i/\sqrt{\varepsilon^*}$ costs
$\mathcal{O}(m)$ and does not require solving a triangular system.
The overall preprocessing cost is therefore $\mathcal{O}(m^3)$.

\paragraph{Per-sweep cost.}
Each sweep visits all $m$ likelihood sites.
At site $i$, computing $v_i=\Gamma x_i$ and updating $\Gamma$ through
the Sherman--Morrison formula each costs $\mathcal{O}(m^2)$.
Updating $\mu$ and the natural mean parameter
$r\leftarrow r+\Delta\eta_i x_i$ costs $\mathcal{O}(m)$.
The incremental updates of $\log|\Gamma|$, the Gamma parameters
$a$ and $b$, and the site constant $\log Z_i$ require
$\mathcal{O}(1)$ work per site.
The hybrid moment calculations require a fixed number of univariate
noncentral-$t$ evaluations, whose cost is treated as bounded under
the convention stated above.
Thus, each site update costs $\mathcal{O}(m^2)$ and a complete sweep
costs $\mathcal{O}(m^3)$.

\paragraph{Evidence evaluation.}
At termination, $r$, $\log|\Gamma|$, $a$, $b$, and the site constants
$\{\log Z_i\}_{i=1}^m$ are available from the updates performed during
the sweeps.
For the Gaussian contribution $\log Z_q^{(\beta)}$, evaluating
$r^\top\mu$ costs $\mathcal{O}(m)$, while
$\log|\Omega|=m\log(1/\varepsilon^*)$ is computed in
$\mathcal{O}(1)$ and $\log|\Gamma|$ is already available.
The Gamma contribution $\log Z_q^{(\lambda)}$ costs
$\mathcal{O}(1)$.
Summing the stored site constants costs $\mathcal{O}(m)$.
The final evaluation of the log marginal likelihood therefore costs
$\mathcal{O}(m)$.

\paragraph{Overall complexity.}
Including preprocessing, $S$ sweeps, and the final evidence evaluation,
the overall computational cost is
\[
  \mathcal{O}(m^3+S m^3+m)
  =
  \mathcal{O}((S+1)m^3).
\]
Storing $P$ and $\Gamma$ requires $\mathcal{O}(m^2)$ memory, while
the site parameters and the remaining vectors require
$\mathcal{O}(m)$ memory.
The costs of the two algorithms are compared in
Section~\ref{sec:comp_cost_SG}.
\ech

\FloatBarrier
\section{Implementation details for structured Gaussian EP}
\label{sec:structured_algorithm_cost}

The structured Gaussian EP approximation uses the same Gaussian rank-one algebra as the Gaussian component of Gaussian-Gamma EP, but applies it to the augmented vector \(\theta=(\beta^\top,w)^\top\).
Recalling the manuscript, let
\begin{equation}
\label{eq:structured_Qr}
  Q =
  \begin{pmatrix}
  \Omega^{-1} & 0 \\
  0 & 0
  \end{pmatrix}
  + \sum_{i=1}^m \tau_i a_i a_i^\top
  + \tau_w e_w e_w^\top,
  \qquad
  r = \sum_{i=1}^m \eta_i a_i + \eta_w e_w,
\end{equation}
where \(e_w=(0,\ldots,0,1)^\top\in\R^{m+1}\).
Then \(V=Q^{-1}\) and \(\mu_\theta=Vr\).

After any site update, the precision matrix changes by a rank-one term
\(Q^{\new}=Q+\Delta\tau\, aa^\top\), where \(a=a_i\) for a likelihood site and
\(a=e_w\) for the prior site.  Setting \(v=Va\), \(s^2=a^\top Va\), and
\(m_a=a^\top \mu_\theta\), the Sherman--Morrison updates are
\begin{align}
\label{eq:structured_SM_cov}
  V^{\new}
  &= V - \frac{\Delta\tau}{1+\Delta\tau s^2}vv^\top,\\
\label{eq:structured_SM_mean}
  \mu_\theta^{\new}
  &= \mu_\theta + v\left\{\Delta\eta
    - \frac{\Delta\tau}{1+\Delta\tau s^2}(m_a+\Delta\eta s^2)\right\},
\end{align}
and the log-determinant is updated as
\begin{equation}
\label{eq:structured_logdet_update}
  \log|V^{\new}| = \log|V| - \log(1+\Delta\tau s^2).
\end{equation}
The same formulas are used for likelihood sites and for the \(w\)-prior site, with only
the direction vector \(a\) changing.

Before giving the pseudocode for the proposed structured EP algorithm, we briefly describe the initialization, damping, and convergence assessment, which are based on the same principles used for the Gaussian-Gamma EP.

\paragraph{Initialization.}
A convenient initialization is obtained by moment matching the exact prior \(p_w\).  Since
\(w=\sqrt\lambda\) and \(\lambda\sim\mathrm{Ga}(\nu/2,\nu/2)\),
\begin{equation}
\label{eq:w_prior_mean_var}
  \E(w)
  = \left(\frac{\nu}{2}\right)^{-1/2}
    \frac{\Gamma\{(\nu+1)/2\}}{\Gamma(\nu/2)},
  \qquad
  \E(w^2)=1,
  \qquad
  \Var(w)=1-\{\E(w)\}^2 .
\end{equation}
The initial \(w\)-site is then set to
\(\tau_w=1/\Var(w)\), \(\eta_w=\E(w)/\Var(w)\), and
\(\log Z_w=\log\Psi(\eta_w,\tau_w)\).
All likelihood sites are initialized to one by setting their natural parameters and log site constants to zero.

\paragraph{Damping.}
Let \(\delta\in(0,1]\) denote the damping factor.  For a likelihood site \(i\), after
computing the undamped update \((\tau_i^{\mathrm{new}},\eta_i^{\mathrm{new}})\), the actual
site parameters are set to
\[
  \tau_i \leftarrow (1-\delta)\tau_i+\delta\tau_i^{\mathrm{new}},
  \qquad
  \eta_i \leftarrow (1-\delta)\eta_i+\delta\eta_i^{\mathrm{new}}.
\]
For the \(w\)-prior site, after computing the undamped update
\((\tau_w^{\mathrm{new}},\eta_w^{\mathrm{new}})\), we analogously set
\[
  \tau_w \leftarrow (1-\delta)\tau_w+\delta\tau_w^{\mathrm{new}},
  \qquad
  \eta_w \leftarrow (1-\delta)\eta_w+\delta\eta_w^{\mathrm{new}}.
\]
The global Gaussian parameters \((V,\mu_\theta)\), the log-determinant \(\log|V|\), and the site
constants \(\log Z_i\) and \(\log Z_w\) are updated using the damped increments.
\augu
\paragraph{Convergence.}
Each sweep visits all likelihood sites and, when $u\ne 0$, the $w$-site.
If $u= 0$, the $w$-site remains fixed at its initial value, as described in Section~\ref{sec:structured_w_update}.
We declare convergence at the end of a sweep when all three conditions hold.
\begin{itemize}
    \item [(i)] the largest scale-free change in the site parameters is smaller than $\epsilon_{\mathrm{site}}=10^{-3}$;
    \item [(ii)] the absolute change in $\log\hat p$ between successive sweeps is smaller than $\epsilon_{\log p}=10^{-6}$;
    \item [(iii)] no required site update was skipped during the last sweep.
\end{itemize}
As in Gaussian-Gamma EP, we measure the undamped changes in the site parameters relative to the marginal scale of the variable along the corresponding site direction. Specifically, for each site $i$, we compute
\[
\max\left\{
|\tau_i^{\mathrm{new}}-\tau_i|s_i^2,\;
|\eta_i^{\mathrm{new}}-\eta_i|s_i
\right\},
\]
where $s_i^2$ denotes the current marginal variance along that direction.
The maximum in (i) is taken over all likelihood sites and, when $u\ne 0$, the $w$-site. The structured Gaussian EP algorithm is given in Algorithm~\ref{alg:structured_gaussian_ep}.
\ech
\begin{algorithm}[h]
\caption{Pseudocode for structured Gaussian EP}
\label{alg:structured_gaussian_ep}
\begin{enumerate}
  \item \textbf{Pre-computation.}
    Set \(\varepsilon^* = \varepsilon_{\mathrm{frac}}\lambda_{\min}(\Sigma)\) for a
    chosen fraction \(\varepsilon_{\mathrm{frac}}\in(0,1)\); compute
    \(P=\operatorname{chol}(\Sigma-\varepsilon^*I_m)^\top\); set
    \(x_i=P_{i\cdot}^\top\) and \(\kappa_i=u_i/\sqrt{\varepsilon^*}\),
    \(i=1,\ldots,m\); set \(\Omega=(1/\varepsilon^*)I_m\).  Define
    \[
      a_i=(x_i^\top,\kappa_i)^\top\in\mathbb{R}^{m+1},
      \qquad
      e_w=(0,\ldots,0,1)^\top\in\mathbb{R}^{m+1}.
    \]

  \item \textbf{Initialization.}
    Set \(\tau_i=\eta_i=0\) and \(\log Z_i=0\) for all \(i=1,\ldots,m\).  Initialize
    the \(w\)-site by matching the first two moments of \(p_w\) as in
    \eqref{eq:w_prior_mean_var}, giving \((\tau_w,\eta_w,\log Z_w)\).
    Form
    \(Q,r,V,\mu_\theta\) from \eqref{eq:structured_Qr}, and initialize \(\log|V|\).

  \item \textbf{Sweeps.} Repeat until convergence:
    \begin{enumerate}
      \item \textbf{Likelihood-site updates.} For \(i=1,\ldots,m\):
      \begin{enumerate}
        \item \textit{Current marginal.}
          Compute \(v_i=Va_i\), \(s_i^2=a_i^\top v_i\), and \(m_i=a_i^\top \mu_\theta\).
        \item \textit{Gaussian cavity.}
          Remove site \(i\) in the scalar projection \(z_i=a_i^\top\theta\):
          \[
            \tau_{-i}=1/s_i^2-\tau_i,
            \qquad
            \eta_{-i}=m_i/s_i^2-\eta_i,
          \]
          and set \(s_{-i}^2=1/\tau_{-i}\), \(m_{-i}=\eta_{-i}/\tau_{-i}\).
        \item \textit{Hybrid normalizer and moments.}
          Compute \(\widetilde Z_i\), \(\widetilde\mu_i^{(z_i)}\), and
          \(\widetilde v_i^{(z_i)}\) as in Proposition~\ref{prop:structured_likelihood_moments}.
        \item \textit{Undamped site update.}
          Compute \(\tau_i^{\mathrm{new}},\eta_i^{\mathrm{new}}\) from
          Section~\ref{sec:structured_likelihood_update}.
        \item \textit{Damping.}
          Apply damping with factor \(\delta\), record
          \(\Delta\tau_i,\Delta\eta_i\), and replace the old site parameters by their
          damped values.
        \item \textit{Site constant.}
          Update \(\log Z_i\) as in
          Section~\ref{sec:structured_likelihood_update} with the damped
          site parameters and the tilted normalizer \(\widetilde Z_i\).
        \item \textit{Global Gaussian update.}
            Update \(V\), \(\mu_\theta\), and \(\log|V|\) using
            \eqref{eq:structured_SM_cov}--\eqref{eq:structured_logdet_update}
            with direction \(a=a_i\), and set
            \(r\leftarrow r+\Delta\eta_i a_i\).
      \end{enumerate}

      \item \textbf{Prior-site update for \(w\).} \augu Perform this update only if \(u\ne 0\)\ech.
      \begin{enumerate}
        \item \textit{Current marginal.}
          Extract \(s_w^2=e_w^\top V e_w\) and \(m_w=e_w^\top \mu_\theta\).
        \item \textit{Gaussian cavity.}
          Remove the \(w\)-site:
          \[
            \tau_{-w}=1/s_w^2-\tau_w,
            \qquad
            \eta_{-w}=m_w/s_w^2-\eta_w,
          \]
          and set \(s_{-w}^2=1/\tau_{-w}\), \(m_{-w}=\eta_{-w}/\tau_{-w}\).
        \item \textit{Hybrid normalizer and moments.}
          Compute (numerically) \(J_0,J_1,J_2\), defined in Section~\ref{sec:structured_w_update}; then obtain
          \(\widetilde Z_w\), \(\widetilde\mu_w\), and \(\widetilde v_w\) as in Proposition~\ref{prop:structured_w_moments}.
        \item \textit{Undamped site update.}
          Compute \(\tau_w^{\mathrm{new}},\eta_w^{\mathrm{new}}\) as in Section~\ref{sec:structured_w_update}.
        \item \textit{Damping.}
          Apply damping with factor \(\delta\), record
          \(\Delta\tau_w,\Delta\eta_w\), and replace the old \(w\)-site parameters by
          their damped values.
        \item \textit{Site constant.}
          Update \(\log Z_w\) as in Section~\ref{sec:structured_w_update}, with the damped site
          parameters and the tilted normalizer \(\widetilde Z_w\).
        \item \textit{Global Gaussian update.}
        Update \(V\), \(\mu_\theta\), and \(\log|V|\) using
        \eqref{eq:structured_SM_cov}--\eqref{eq:structured_logdet_update}
        with direction \(a=e_w\), and set
        \(r\leftarrow r+\Delta\eta_w e_w\).
      \end{enumerate}
    \end{enumerate}

  \item \textbf{Evidence.}
  Compute
  \vspace*{-5pt}
  \[
    \log Z_q^{\textsc{sg}}
    =
    \frac12\log(2\pi)
    -
    \frac12\log|\Omega|
    +
    \frac12\log|V|
    +
    \frac12 r^\top \mu_\theta,
  \]
  and return
  \[
    \log \widehat{\rt}_m^{\textsc{sg}}(u;\Sigma,\nu)
    =
    \log Z_q^{\textsc{sg}}
    -
    \sum_{i=1}^m \log Z_i
    -
    \log Z_w .
  \]
\end{enumerate}
\vspace*{-5pt}
\end{algorithm}
\FloatBarrier

\augu
\subsection{Computational cost}
\label{sec:comp_cost_SG}

We use the same dense-matrix setting and computational cost convention
as in Section~\ref{sec:cost}. Let $S$ denote the number of EP sweeps
performed. We retain the scalar quadrature cost explicitly, denoting
by $N_w$ an upper bound on the number of integrand evaluations required
for one update of the $w$-prior site.

\paragraph{Preprocessing.}
As for Gaussian-Gamma EP, computing $\lambda_{\min}(\Sigma)$ and
the Cholesky factor of $\widetilde\Sigma=\Sigma-\varepsilon^*I_m$
each costs $\mathcal{O}(m^3)$.
Computing all $\kappa_i=u_i/\sqrt{\varepsilon^*}$ costs
$\mathcal{O}(m)$.
The overall preprocessing cost is therefore $\mathcal{O}(m^3)$.

\paragraph{Per-sweep cost.}
Each sweep visits the $m$ likelihood sites and, when $u\ne 0$, the $w$-site.
At likelihood site $i$, computing $v_i=Va_i$ and performing the
Sherman--Morrison update of the full $(m+1)\times(m+1)$ covariance
matrix $V$ each costs $\mathcal{O}(m^2)$.
Updating $\mu_\theta$ and the natural mean parameter
$r\leftarrow r+\Delta\eta_i a_i$ costs $\mathcal{O}(m)$.
The probit hybrid moments, site constant, and incremental
log-determinant update require $\mathcal{O}(1)$ work per site.
The likelihood-site updates therefore cost $\mathcal{O}(m^3)$
per sweep.

For the $w$-prior site, evaluating the scalar integrals
$J_0,J_1,J_2$ costs $\mathcal{O}(N_w)$.
The corresponding Gaussian update uses
$Ve_w$, the last column of $V$.
Updating the full covariance matrix through the resulting outer
product costs $\mathcal{O}(m^2)$, while updating $\mu_\theta$
and $r$ costs $\mathcal{O}(m)$.
Thus, a complete sweep costs
\begin{equation}
\label{eq:structured_cost_per_sweep}
  \mathcal{O}(m^3+N_w).
\end{equation}

\paragraph{Evidence evaluation.}
At termination, $r$, $\log|V|$, the likelihood-site constants
$\{\log Z_i\}_{i=1}^m$, and the prior-site constant $\log Z_w$
are available from the updates performed during the sweeps.
Evaluating $r^\top\mu_\theta$ and summing the likelihood-site
constants each costs $\mathcal{O}(m)$.
The remaining terms in $\log Z_q^{\textsc{sg}}$, including
$\log|\Omega|=m\log(1/\varepsilon^*)$, cost $\mathcal{O}(1)$.
The final evaluation of the log marginal likelihood therefore
costs $\mathcal{O}(m)$.

\paragraph{Overall complexity.}
Including preprocessing, $S$ sweeps, and the final evidence evaluation,
the overall computational cost is
\[
  \mathcal{O}(m^3+S m^3+S N_w+m)
  =
  \mathcal{O}((S+1)m^3+S N_w).
\]
When the quadrature workload $N_w$ remains bounded as $m$ increases,
this reduces to $\mathcal{O}((S+1)m^3)$, matching the leading-order
complexity of Gaussian-Gamma EP.
Storing $P$ and $V$ requires $\mathcal{O}(m^2)$ memory, while
the site parameters and the remaining vectors require
$\mathcal{O}(m)$ memory.
Table~\ref{tab:cost_comparison} compares the computational costs
of the two algorithms.

\begin{table}[ht]
\centering
\renewcommand{\arraystretch}{1.2}
\begin{tabularx}{\linewidth}{@{}Xcc@{}}
\hline
Phase & Gaussian-Gamma EP & Structured Gaussian EP \\
\hline
Preprocessing
  & $\mathcal{O}(m^3)$
  & $\mathcal{O}(m^3)$ \\
One likelihood-site update
  & $\mathcal{O}(m^2)$
  & $\mathcal{O}(m^2)$ \\
One complete sweep
  & $\mathcal{O}(m^3)$
  & $\mathcal{O}(m^3+N_w)$ \\
Final evidence evaluation
  & $\mathcal{O}(m)$
  & $\mathcal{O}(m)$ \\
\hline
Total for $S$ sweeps, including preprocessing
  & $\mathcal{O}((S+1)m^3)$
  & $\mathcal{O}((S+1)m^3+S N_w)$ \\
\hline
\end{tabularx}
\caption{Computational costs of the two EP algorithms for dense
matrices. Here $S$ is the number of sweeps performed and $N_w$
bounds the number of integrand evaluations per update of the
$w$-prior site. Scalar function evaluations are treated as having
bounded cost with respect to $m$. Both algorithms require
$\mathcal{O}(m^2)$ storage.}
\label{tab:cost_comparison}
\end{table}
\ech

\FloatBarrier
\section{Additional results}

This section provides additional results complementing the numerical experiments presented in the main text. We report further evidence on the accuracy and robustness of the proposed methods across the four simulation studies, together with a detailed analysis of their computational performance.

In Figures~\ref{fig:supp_const_dlog_A}--\ref{fig:supp_rnorm_dp_A}, columns correspond to the dimension $m$, while rows distinguish the correlation structure and, where applicable, the degrees of freedom. Boxplots summarize the 30 replicates, and negative errors indicate underestimation. TLR is reported only for Type~A, as it failed for Types~B and~C in all runs. \augu For deterministic EP approximations, any spread observed when MET is used as the reference reflects the Monte Carlo variability of the MET estimate rather than variability of the EP algorithm itself\ech.

\subsection{Estimation accuracy}
\label{sec:supp_accuracy}

Figures~1 and~2 of the main text report the relative error on the log-probability scale for Type~A with $\rho=0.50$ and for Types~B and~C, under constant and random thresholds, respectively. Here, we complete this comparison by considering the remaining correlation levels for Type~A and by examining the results on the original probability scale.

\begin{figure}[ht]
	\centering
	\includegraphics[width=\linewidth]{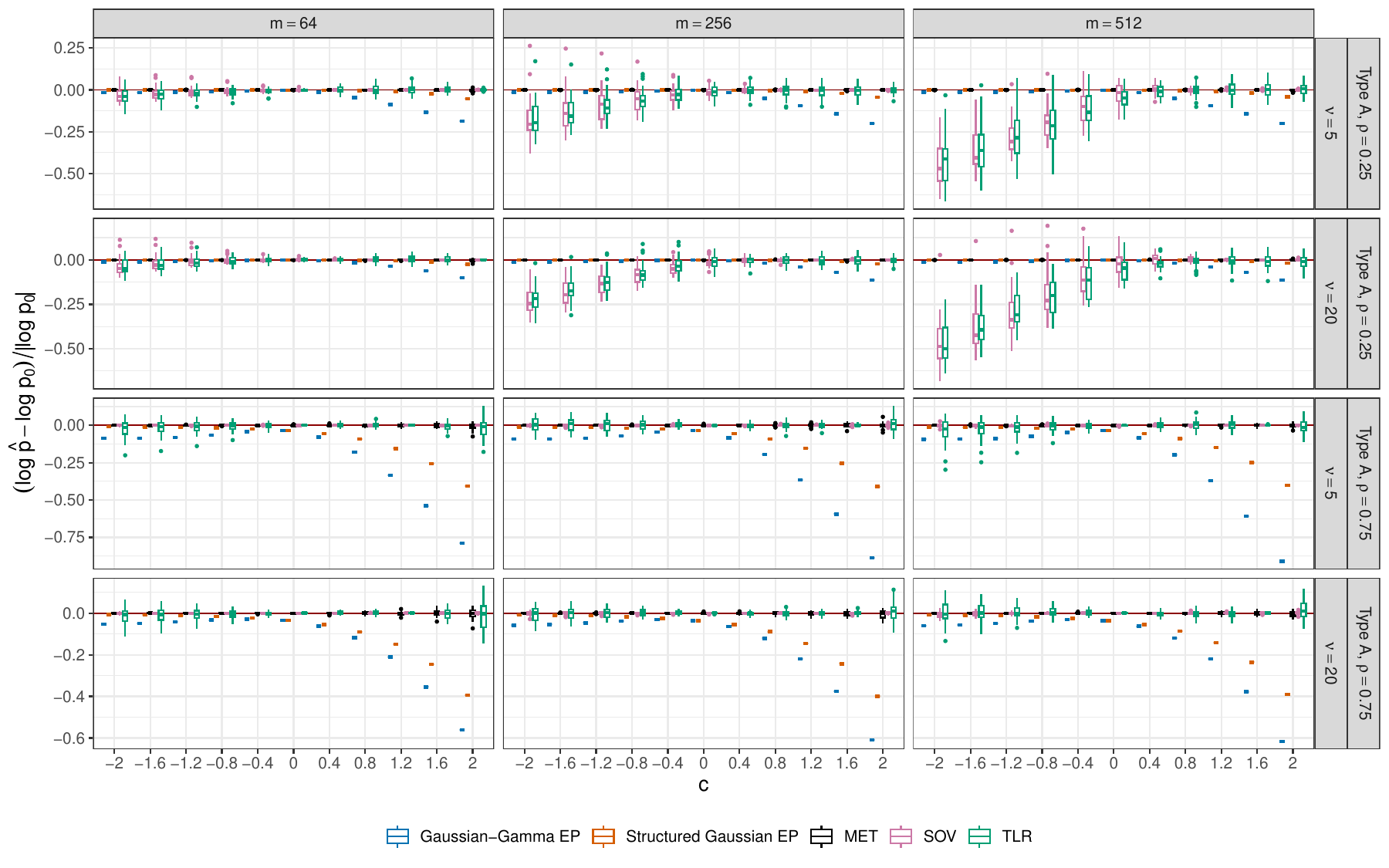}
	\caption[Relative error on the log scale, constant thresholds, Type A]{
	Constant-threshold scenario for Type~A with $\rho\in\{0.25,0.75\}$. Relative error on the log-probability scale,
	$(\log\hat p-\log p_0)/|\log p_0|$, with respect to the reference value $p_0$ computed by adaptive quadrature, for $\nu\in\{5,20\}$.
	The horizontal axis reports eleven equally spaced values of $c\in[-2,2]$.
	}
	\label{fig:supp_const_dlog_A}
\end{figure}

\begin{figure}[ht]
	\centering
	\includegraphics[width=\linewidth]{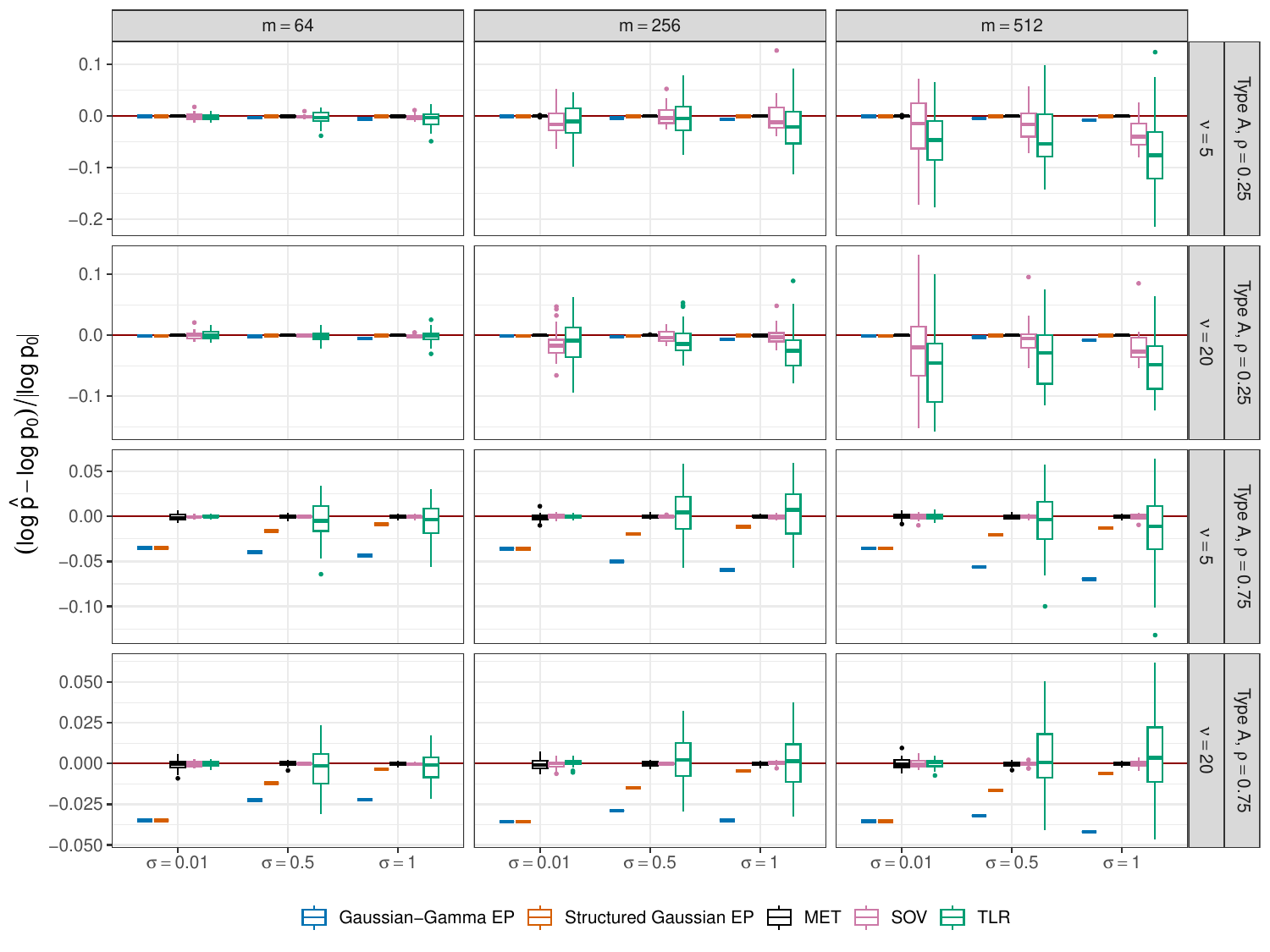}
	\caption[Relative error on the log scale, random thresholds, Type A]{
	Random-threshold scenario for Type~A with $\rho\in\{0.25,0.75\}$. Relative error on the log-probability scale,
	$(\log\hat p-\log p_0)/|\log p_0|$, with respect to the reference value $p_0$ computed by adaptive quadrature, for $\nu\in\{5,20\}$.
	The horizontal axis reports $\sigma\in\{0.01,0.5,1\}$, using the same realization of $z$ across methods and matrices of the same dimension.
	}
	\label{fig:supp_rnorm_dlog_A}
\end{figure}

\begin{figure}[ht]
	\centering
	\includegraphics[width=\linewidth]{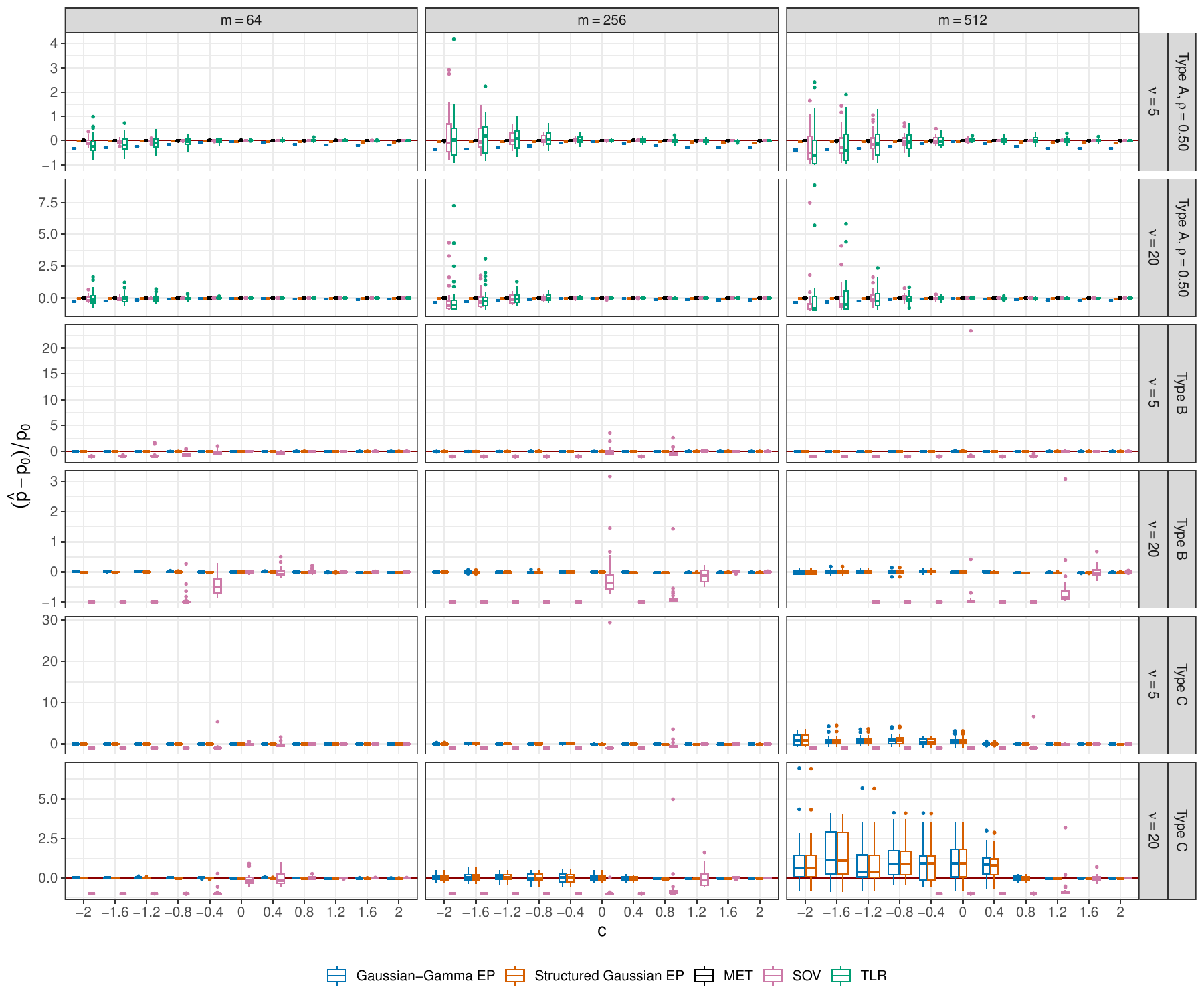}
	\caption[Relative error on the probability scale, constant thresholds]{
	Constant-threshold scenario on the original probability scale.
	Relative error $(\hat p-p_0)/p_0$ for Type~A with $\rho=0.50$ and for Types~B and~C, for $\nu\in\{5,20\}$.
	For Type~A, $p_0$ is computed by adaptive quadrature; for Types~B and~C, it is the MET estimate.
	The horizontal axis reports eleven equally spaced values of $c\in[-2,2]$.
	}
	\label{fig:supp_const_dp_ABC}
\end{figure}

\begin{figure}[t]
	\centering
	\includegraphics[width=\linewidth]{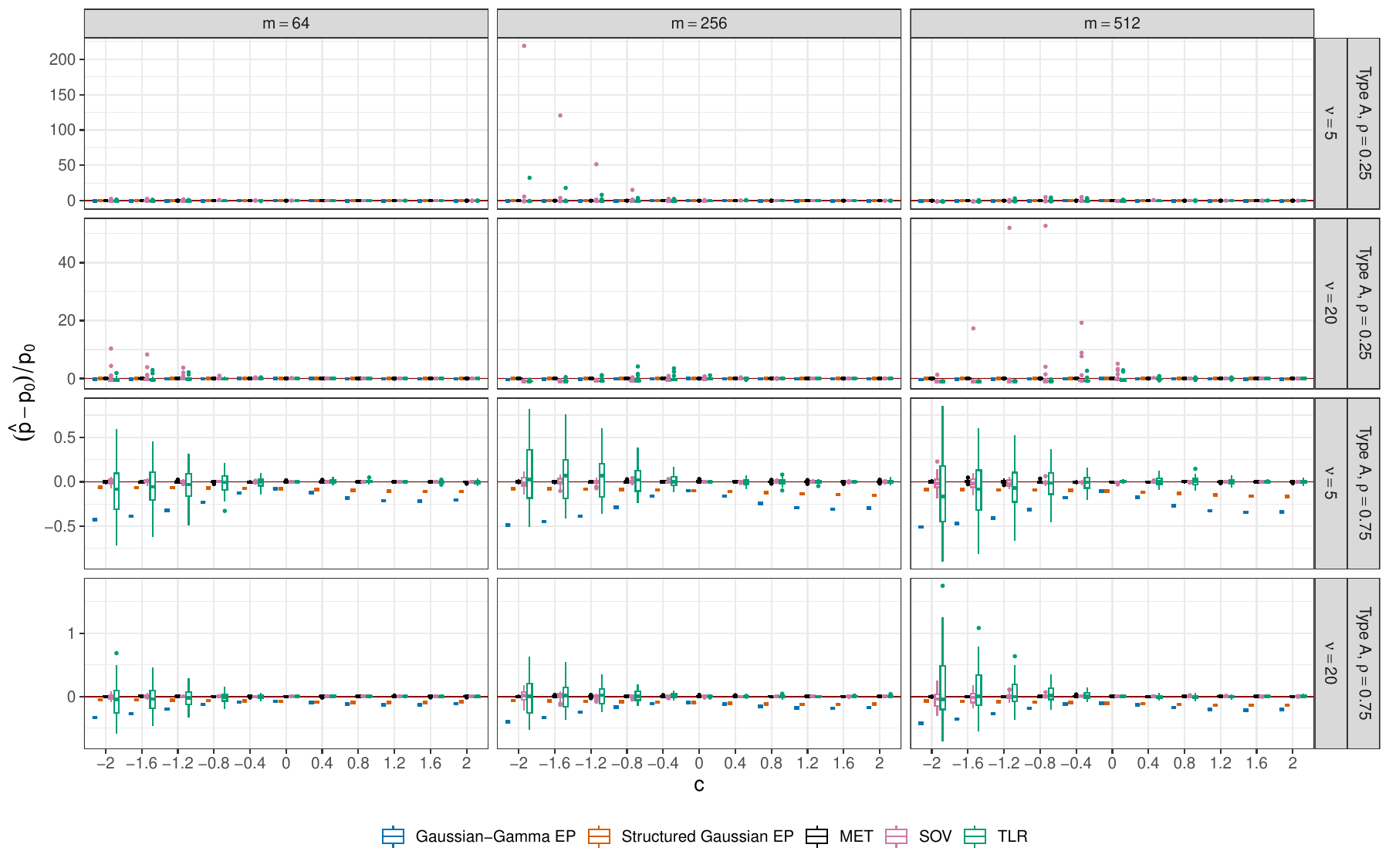}
	\caption[Relative error on the probability scale, constant thresholds, Type A]{
	Constant-threshold scenario on the original probability scale for Type~A with $\rho\in\{0.25,0.75\}$.
	Relative error $(\hat p-p_0)/p_0$ with respect to the reference value $p_0$ computed by adaptive quadrature, for $\nu\in\{5,20\}$.
	The horizontal axis reports eleven equally spaced values of $c\in[-2,2]$.
	}
	\label{fig:supp_const_dp_A}
\end{figure}

\begin{figure}[ht]
	\centering
	\includegraphics[width=\linewidth]{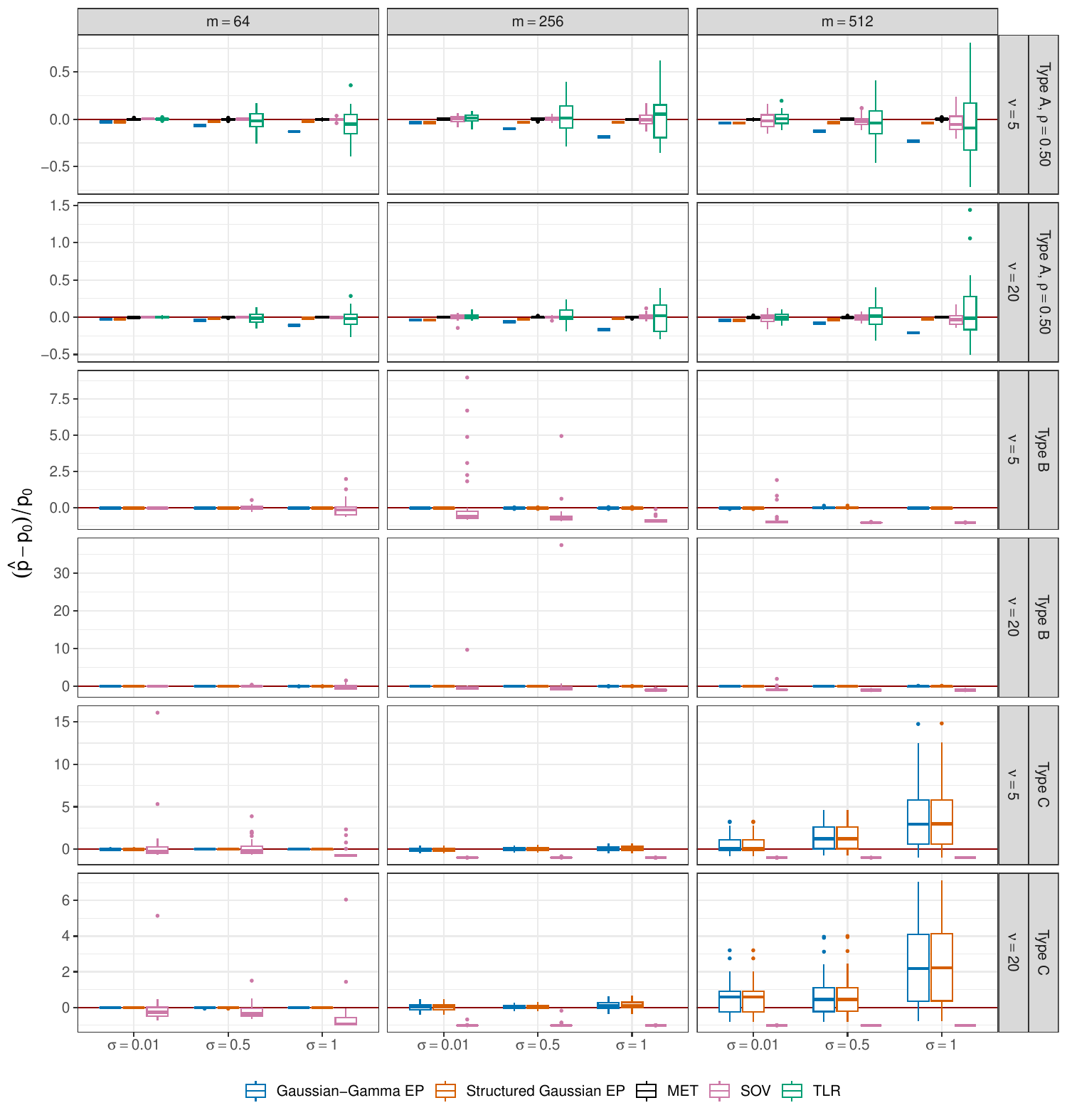}
	\caption[Relative error on the probability scale, random thresholds]{
	Random-threshold scenario on the original probability scale.
	Relative error $(\hat p-p_0)/p_0$ for Type~A with $\rho=0.50$ and for Types~B and~C, for $\nu\in\{5,20\}$.
	For Type~A, $p_0$ is computed by adaptive quadrature; for Types~B and~C, it is the MET estimate.
	The horizontal axis reports $\sigma\in\{0.01,0.5,1\}$, using the same realization of $z$ across methods and matrices of the same dimension.
	}
	\label{fig:supp_rnorm_dp_ABC}
\end{figure}

\begin{figure}[ht]
	\centering
	\includegraphics[width=\linewidth]{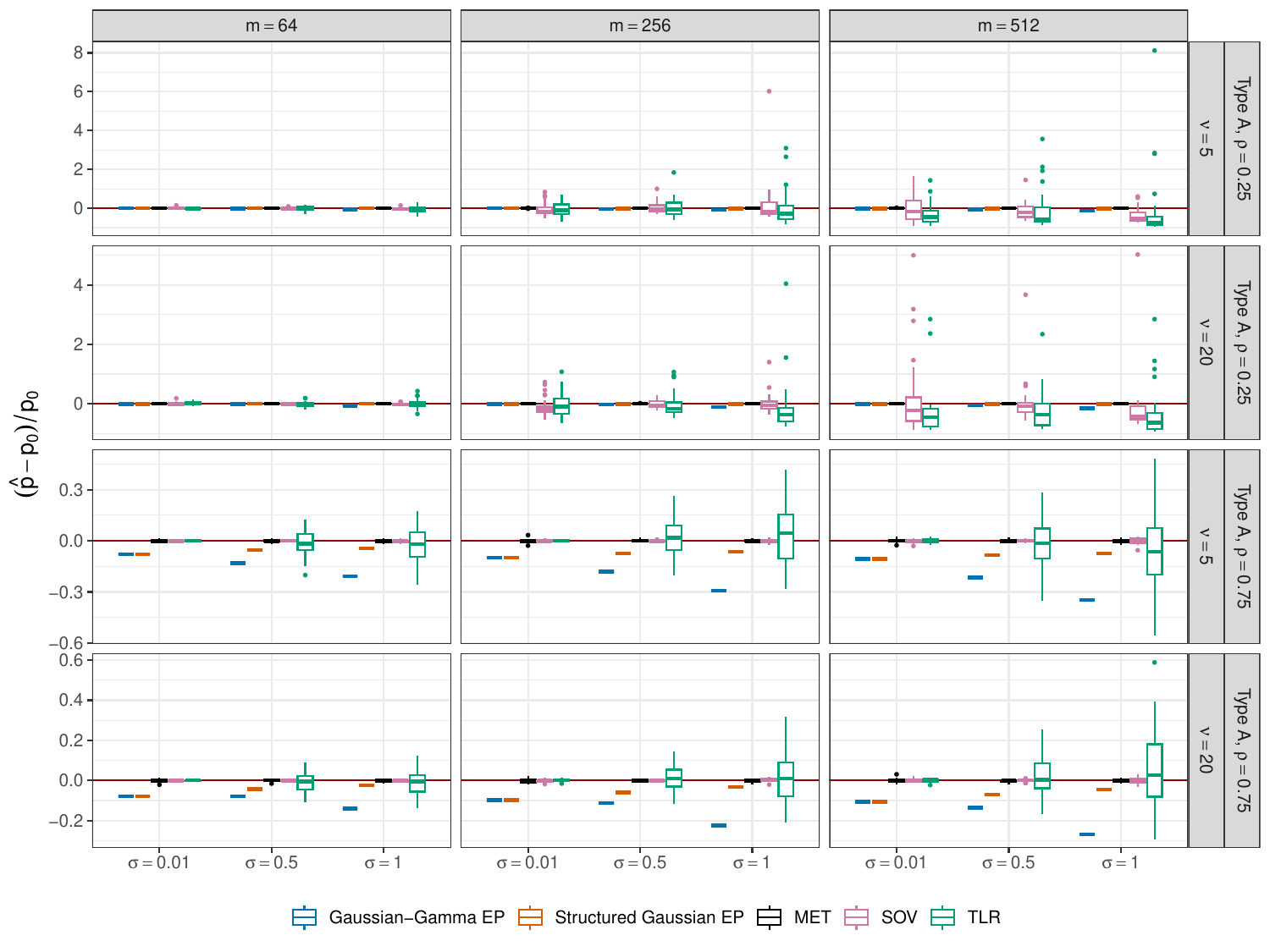}
	\caption[Relative error on the probability scale, random thresholds, Type A]{
	Random-threshold scenario on the original probability scale for Type~A with $\rho\in\{0.25,0.75\}$.
	Relative error $(\hat p-p_0)/p_0$ with respect to the reference value $p_0$ computed by adaptive quadrature, for $\nu\in\{5,20\}$.
	The horizontal axis reports $\sigma\in\{0.01,0.5,1\}$, using the same realization of $z$ across methods and matrices of the same dimension.
	}
	\label{fig:supp_rnorm_dp_A}
\end{figure}

We first complete the analysis of the constant-correlation setting. Figures~\ref{fig:supp_const_dlog_A} and~\ref{fig:supp_rnorm_dlog_A} report the corresponding log-scale results for Type~A with $\rho=0.25$ and $\rho=0.75$, under constant and random thresholds. The conclusions are consistent with those obtained for $\rho=0.50$, while clarifying the role of the correlation strength. Both EP approximations tend to underestimate the target probability, and the bias generally increases with $\rho$. At $\rho=0.25$, both methods remain reasonably accurate, whereas at $\rho=0.75$ the underestimation becomes more pronounced and is already visible around the origin. For the Gaussian-Gamma EP, the discrepancy further increases at large thresholds. Across all these settings, the structured Gaussian EP is generally more accurate than the Gaussian-Gamma EP. This difference is particularly apparent under random thresholds: as $\sigma$ increases, the Gaussian-Gamma EP progressively deteriorates, whereas the structured Gaussian EP remains comparatively stable or, in some cases, is even improving. SOV and TLR show the opposite pattern across correlation levels: they are accurate for $\rho=0.75$, but their left-tail accuracy declines as the dimension increases when $\rho=0.25$.
\augu 
A complementary view is obtained by examining errors on the original probability scale. Figures~\ref{fig:supp_const_dp_ABC} and~\ref{fig:supp_rnorm_dp_ABC} provide this comparison for the settings displayed in the main text, while Figures~\ref{fig:supp_const_dp_A} and~\ref{fig:supp_rnorm_dp_A} complete it for Type~A with $\rho=0.25$ and $\rho=0.75$. Discrepancies in the left tail are more apparent on the original probability scale, since the large values of $|\log p_0|$ in this region attenuate the relative errors on the log-probability scale. In particular, the Gaussian-Gamma EP exhibits substantially greater underestimation than the structured Gaussian EP, which remains more accurate in this region. The same figures also make the increasing variability of SOV and TLR in the left tail more evident.

For Types~B and~C, both EP approximations remain close to MET across the settings considered. The main exception is Type~C with $m=512$, where the discrepancies from MET on the probability scale are comparable to the Monte Carlo variability of MET itself and should therefore not be attributed solely to the EP approximations. By contrast, SOV shows a clear deterioration for $m\ge256$, with severe underestimation and, in some configurations, non-finite estimates, which are omitted from the figures.
\ech

\FloatBarrier
\augu
\subsection{Robustness of the EP algorithms}
\label{sec:supp_robustness}

We next examine two aspects of the numerical robustness of the proposed EP implementations. First, we assess the sensitivity of the resulting probability estimates to the choice of $\varepsilon_{\mathrm{frac}}$. Table~\ref{tab:eps_discrepancy} reports, for each matrix type, EP method and each value of $\varepsilon_{\mathrm{frac}}\in\{0.01,0.25,0.75,0.99\}$, the largest absolute difference between the resulting log-probability estimates and those obtained with $\varepsilon_{\mathrm{frac}}=0.5$.
The maximum is taken over all dimensions, thresholds, degrees of freedom and replicates in the constant-threshold experiment, as well as over all correlation levels for Type~A.
The discrepancies are uniformly negligible and show no systematic dependence on $\varepsilon_{\mathrm{frac}}$, indicating that this tuning parameter has essentially no practical impact on the resulting estimates.

We then examine the behavior of the two EP approximations at $u=0$. As discussed in Section~\ref{sec:numerical_experiments} of the main text, both methods recover the Gaussian probit EP updates of~\citet{fasano2025multivariate} in this setting. Table~\ref{tab:gaussian_ep_discrepancy} provides a numerical check of this equivalence. The absolute discrepancies on the log-probability scale are negligible across all settings and show no systematic dependence on $\nu$. The largest discrepancies occur for Type~A matrices.

\begin{table}[ht]
\centering
\begin{tabular}{lrrrrrr}
\toprule
 & \multicolumn{3}{c}{Gaussian-Gamma EP} & \multicolumn{3}{c}{Structured Gaussian EP} \\
\cmidrule(lr){2-4}\cmidrule(lr){5-7}
 & Type A & Type B & Type C & Type A & Type B & Type C \\
\midrule
$\varepsilon_{\mathrm{frac}}=0.01$ & $5.6\cdot10^{-9}$ & $4.0\cdot10^{-9}$ & $1.5\cdot10^{-10}$ & $3.7\cdot10^{-7}$ & $4.3\cdot10^{-10}$ & $4.5\cdot10^{-11}$ \\
$\varepsilon_{\mathrm{frac}}=0.25$ & $5.3\cdot10^{-9}$ & $3.8\cdot10^{-9}$ & $1.9\cdot10^{-10}$ & $3.7\cdot10^{-7}$ & $1.0\cdot10^{-11}$ & $4.4\cdot10^{-11}$ \\
$\varepsilon_{\mathrm{frac}}=0.75$ & $6.4\cdot10^{-9}$ & $1.0\cdot10^{-9}$ & $2.5\cdot10^{-10}$ & $5.6\cdot10^{-12}$ & $8.3\cdot10^{-12}$ & $2.2\cdot10^{-11}$ \\
$\varepsilon_{\mathrm{frac}}=0.99$ & $2.6\cdot10^{-9}$ & $2.4\cdot10^{-9}$ & $2.9\cdot10^{-10}$ & $8.1\cdot10^{-12}$ & $2.9\cdot10^{-11}$ & $4.5\cdot10^{-11}$ \\
\bottomrule
\end{tabular}
\caption{
Sensitivity to $\varepsilon_{\mathrm{frac}}$ in the constant-threshold experiment.
Each entry is the maximum absolute difference in log-probability relative to $\varepsilon_{\mathrm{frac}}=0.5$, taken over all dimensions, thresholds, degrees of freedom and replicates, as well as over all correlation levels for Type~A.
}
\label{tab:eps_discrepancy}
\end{table}

\begin{table}[ht]
\centering
\begin{tabular}{rrrrrrrr}
\toprule
 & & \multicolumn{3}{c}{Gaussian-Gamma EP} & \multicolumn{3}{c}{Structured Gaussian EP} \\
\cmidrule(lr){3-5}\cmidrule(lr){6-8}
$m$ & $\nu$ & Type A & Type B & Type C & Type A & Type B & Type C \\
\midrule
$64$ & $5$ & $7.7\cdot10^{-8}$ & $1.1\cdot10^{-13}$ & $5.1\cdot10^{-11}$ & $7.7\cdot10^{-8}$ & $2.3\cdot10^{-13}$ & $5.0\cdot10^{-11}$ \\
 & $20$ & $7.7\cdot10^{-8}$ & $9.9\cdot10^{-14}$ & $5.1\cdot10^{-11}$ & $7.7\cdot10^{-8}$ & $2.3\cdot10^{-13}$ & $5.0\cdot10^{-11}$ \\
\addlinespace
$256$ & $5$ & $1.2\cdot10^{-7}$ & $1.3\cdot10^{-12}$ & $1.0\cdot10^{-10}$ & $1.2\cdot10^{-7}$ & $8.2\cdot10^{-13}$ & $1.0\cdot10^{-10}$ \\
 & $20$ & $1.2\cdot10^{-7}$ & $1.3\cdot10^{-12}$ & $1.0\cdot10^{-10}$ & $1.2\cdot10^{-7}$ & $9.1\cdot10^{-13}$ & $1.0\cdot10^{-10}$ \\
\addlinespace
$512$ & $5$ & $4.5\cdot10^{-8}$ & $4.5\cdot10^{-12}$ & $1.5\cdot10^{-9}$ & $4.5\cdot10^{-8}$ & $1.0\cdot10^{-11}$ & $1.5\cdot10^{-9}$ \\
 & $20$ & $4.5\cdot10^{-8}$ & $4.5\cdot10^{-12}$ & $1.5\cdot10^{-9}$ & $4.5\cdot10^{-8}$ & $1.0\cdot10^{-11}$ & $1.5\cdot10^{-9}$ \\
\bottomrule
\end{tabular}
\caption{
Evaluation at the origin. Absolute discrepancy on the log-probability scale between each proposed Student-$t$ EP approximation and the Gaussian EP of~\citet{fasano2025multivariate}, by dimension and degrees of freedom. Each entry is maximized over the matrices of the corresponding type, the values of $\varepsilon_{\mathrm{frac}}$, and the replicates.
}
\label{tab:gaussian_ep_discrepancy}
\end{table}
\ech
\FloatBarrier
\clearpage
\subsection{Running times}
\label{sec:supp_costs}

We finally complement the accuracy analysis with a comparison of running times. The times are measured in \texttt{R} around the call of each function (\texttt{TruncatedNormal::pmvt} for MET, \texttt{tlrmvnmvt::pmvt} for SOV and TLR, and \texttt{epmvt::pmvt\_ep} for the EP methods) and therefore reflect the cost of a complete call rather than that of individual computational stages. \augu The timed call includes argument checks, matrix factorizations and method-specific preprocessing, initialization, the EP sweeps or Monte Carlo sampling together with the corresponding convergence or error checks, and the final probability evaluation. 
We used \texttt{R} 4.6.2 and \texttt{epmvt} 0.4.3, with the same initialization and convergence settings across all experiments.
Both EP algorithms converged in all runs.
Within each experiment, grouping the runs by matrix type, dimension and, where applicable, $\sigma$ or $\varepsilon_{\mathrm{frac}}$ (and pooling over the remaining settings), the median number of sweeps was at most 7 for the structured Gaussian EP and at most 11 for the Gaussian-Gamma EP, with overall maxima of 9 and 32, respectively.

\begin{figure}[h]
	\centering
	\includegraphics[width=\linewidth]{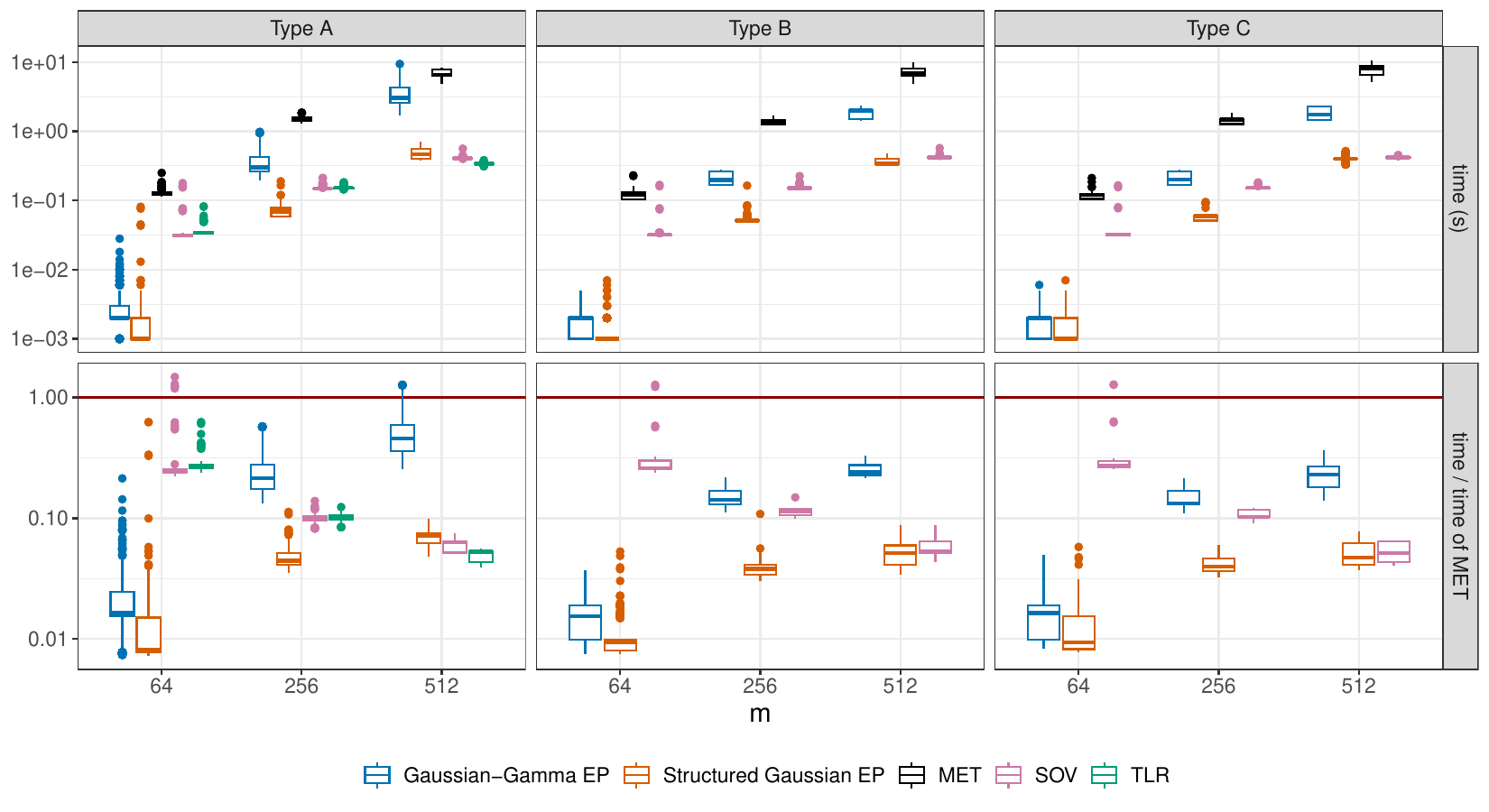}
	\caption[Computing costs, constant thresholds]{
	Running times for the constant-threshold scenario. The top row reports elapsed times in seconds, while the bottom row reports the corresponding ratio relative to MET, both on a logarithmic scale. Columns correspond to the three matrix types. Each boxplot summarizes all replicates across thresholds and degrees of freedom; for Type~A, it also pools the different correlation levels. Ratios are computed run by run relative to the median MET time in the corresponding setting. TLR is shown only for Type~A.
	}
	\label{fig:costs_constant}
\end{figure}

\begin{figure}[th]
	\centering
	\includegraphics[width=\linewidth]{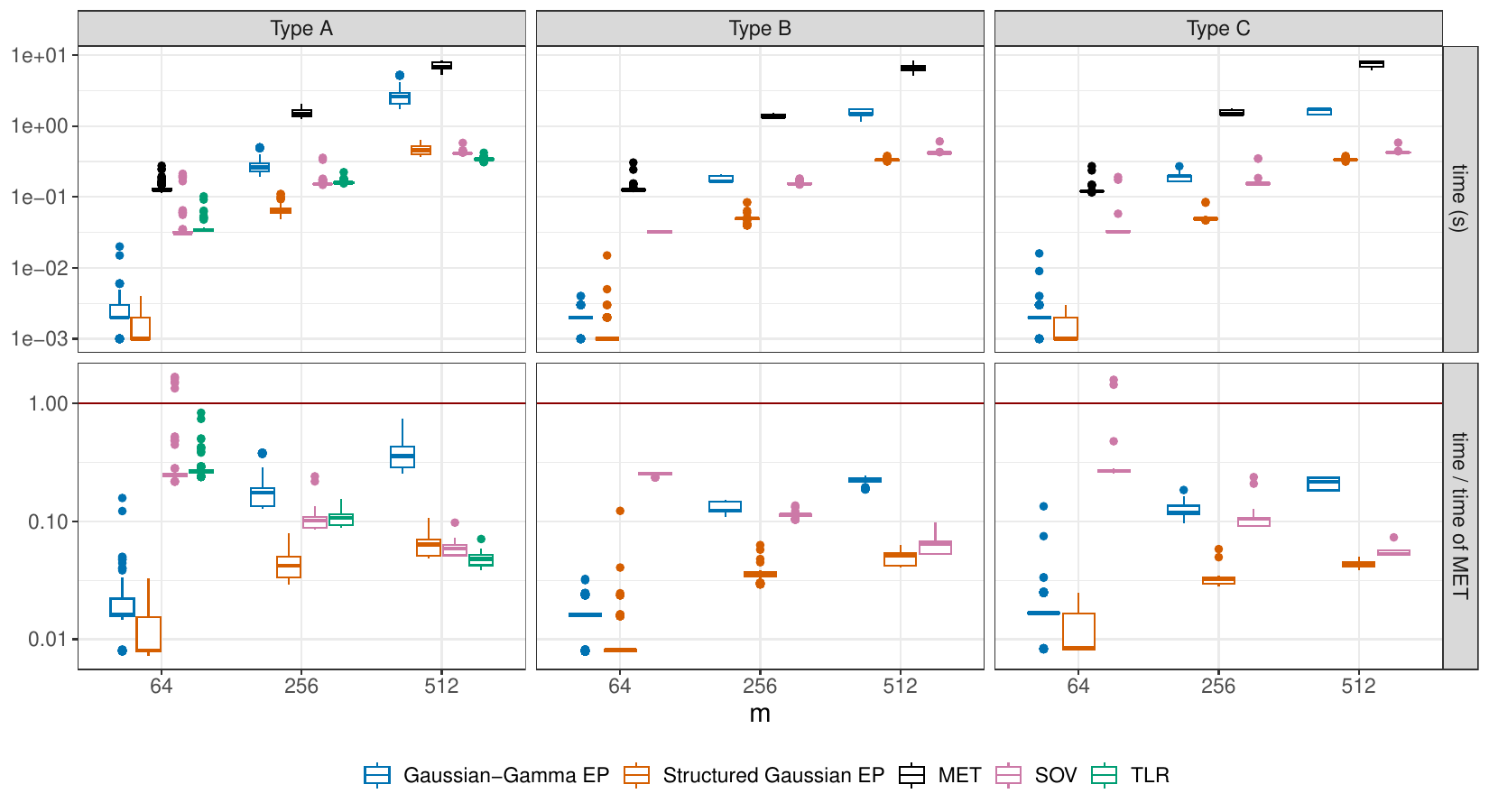}
	\caption[Computing costs, random thresholds]{
	Running times for the random-threshold scenario. The top row reports elapsed times in seconds, while the bottom row reports the corresponding ratio relative to MET, both on a logarithmic scale. Columns correspond to the three matrix types. Each boxplot summarizes all replicates across the values of $\sigma$ and degrees of freedom; for Type~A, it also pools the different correlation levels. Ratios are computed run by run relative to the median MET time in the corresponding setting. TLR is shown only for Type~A.
	}
	\label{fig:costs_random}
\end{figure}

Figures~\ref{fig:costs_constant} and~\ref{fig:costs_random} report the running times for constant and random thresholds, respectively. The pattern is similar across the two threshold scenarios and the three dependence structures. As expected, MET has the highest median running time in every setting shown, whereas the costs of SOV and TLR increase more slowly with dimension.
The EP approximations require only a fraction of MET's runtime, and their computational costs increase with $m$, as expected from the results shown in Table~\ref{tab:cost_comparison}. More specifically, the structured Gaussian EP is the cheaper of the two proposed approximations and is the fastest method at low and moderate dimensions, while remaining competitive with SOV and TLR at the largest dimension considered\ech. The Gaussian-Gamma EP is more computationally demanding, reflecting both the finite-difference evaluation of the noncentral Student-$t$ distribution required by its site updates and, for constant-correlation matrices, a larger number of sweeps needed for convergence. This also explains the higher cost observed for Type~A relative to Types~B and~C.

\FloatBarrier

\end{document}